\documentclass[a4paper,11pt]{article}
\usepackage{jheppub}
\usepackage[T1]{fontenc}
\usepackage{lmodern,microtype,bm,booktabs,amsthm}

\newcommand{\ket}[1]{\lvert#1\rangle}
\newcommand{\bra}[1]{\langle#1\rvert}

\hypersetup{pdftitle={Stabilizer Rényi Entropy of Cosmological Correlators},pdfauthor={Jinwei Chu and Savan Kharel}}
\title{Quantum Magic and Multipartite Entanglement in Cosmology: From Gluons and Gravitons to Qubits}
\author[a]{Jinwei Chu}
\author[b]{and Savan Kharel}
\affiliation[a]{Departament de F\'isica Qu\`antica i Astrof\'isica and Institut de Ci\`encies del Cosmos (ICCUB), Universitat de Barcelona, Mart\'i i Franqu\`es 1, 08028 Barcelona, Spain}
\affiliation[b]{Department of Physics, University of Chicago, Chicago, IL 60637, USA}
\emailAdd{zhu@ub.edu}
\emailAdd{skharel@uchicago.edu}

\abstract{Interactions in the early universe leave an imprint on the helicities of the fluctuations they produce. We develop a framework for reading this imprint with tools from quantum information theory. At fixed momenta, the tree-level Wavefunction of the Universe in de Sitter space assigns to three gluons or three gravitons a three-qubit state. We analyze this state across all momentum triangles using two complementary diagnostics: the phase-invariant order-two stabilizer R\'enyi entropy $\widetilde{\mathcal{M}}_2$ (magic) and the order-two tripartite R\'enyi multi-entropy $S_2^{(3)}$ (entanglement). For Yang-Mills theory and Einstein gravity, we derive closed-form expressions for both quantities and characterize their values on the equilateral triangle, their soft and folded limits, and their extrema, revealing distinct kinematic landscapes for magic and entanglement. Adding the parity-even Weyl-cubed ($W^3$) interaction to Einstein gravity sharpens this separation: reversing the sign of the interfering all-equal-helicity amplitude leaves $\widetilde{\mathcal{M}}_2$ symmetric about exact cancellation, whereas $S_2^{(3)}$ breaks this symmetry. On the equilateral triangle, $S_2^{(3)}$ consequently resolves two equal-magic minima into a product state ($S_2^{(3)}=0$) and a state locally equivalent to the GHZ state ($S_2^{(3)}=\frac{3}{2}\ln 2$), before reaching a state locally equivalent to the $W$ state ($S_2^{(3)}=\ln 3$, the sharp upper bound we prove for \textit{every} pure three-qubit state).}

\begin{document}
\maketitle

\section{Introduction}

In standard inflationary cosmology, primordial perturbations originate as quantum
fluctuations of the vacuum~\cite{Mukhanov:1981xt,Starobinsky:1979ty}. How much of
their quantum origin survives in the correlations we observe today? One approach is
to study how squeezing and decoherence give rise to effectively classical
behaviour~\cite{Martin:2019wta,Grishchuk:1990bj,Albrecht:1992kf,Polarski:1995jg,Kiefer:1998qe,Burgess:2014eoa,Nelson:2016kjm,Burgess:2022nwu}.
A complementary approach is to quantify the entanglement and quantum discord of
primordial perturbations~\cite{Maldacena:2012xp,Martin:2015qta,Brahma:2020zpk} and
to look for signatures of their quantum origin in Bell inequalities or primordial
non-Gaussianity~\cite{Campo:2005sv,Maldacena:2015bha,Martin:2017zxs,Green:2020whw}.
Recent studies have also explored Wigner negativity as a diagnostic of
continuous-variable magic~\cite{Haque:2025pav,Ireland:2026txt} and entanglement
between the polarizations of inflationary
gravitons~\cite{Tejerina-Perez:2026yrq,Tejerina-Perez:2026iaw,Soda:2026gyh}.

Cosmological correlators also tell us about the interactions that generated these
fluctuations. Much of the recent interest in correlators stems from their connection
to scattering amplitudes~\cite{Arkani-Hamed:2018kmz,Baumann:2022jpr}.\footnote{For a
recent review, see Ref.~\cite{Albayrak:2026auu}.} For instance, after analytic
continuation, the leading total-energy singularity of a tree-level wavefunction
coefficient can encode the corresponding flat-space amplitude. For spinning fields,
related work in anti-de Sitter space has developed momentum-space methods for
computing gluon and graviton
correlators~\cite{Albayrak:2018tam,Albayrak:2019yve,Albayrak:2023kfk}. In de Sitter
space, the four-graviton wavefunction coefficient has been computed
directly~\cite{Bonifacio:2022vwa} and rewritten in a compact form starting from
gluons~\cite{Armstrong:2023phb}.

In flat space, what can the spin correlations of outgoing particles tell us about
the underlying interaction? For a specified incoming state and fixed external
momenta, the scattering amplitudes determine the outgoing spin state when all other
quantum numbers are fixed; in processes with two spin states per particle, each
outgoing leg supplies one qubit. A substantial body of work has examined
\emph{entanglement} in scattering
processes~\cite{Seki:2014cgq,Peschanski:2016hgk,Grignani:2016igg,
Cervera-Lierta:2017tdt,Beane:2018oxh,Cheung:2020uts,Afik:2020onf,
Fabbrichesi:2021npl,Low:2021ufv,Beane:2021zvo,Severi:2021cnj,
Fonseca:2021uhy,Fan:2021qxa,Aoude:2022imd,Fedida:2022izl,Liu:2022grf,
Shivashankara:2023koj,Miller:2023ujx,Miller:2023snw,Morales:2023gow,
Carena:2023vjc,ATLAS:2023fsd,Blasone:2024dud,Barr:2024djo,Aoude:2024xpx,
Duch:2024pep,Hu:2024hex,Kowalska:2024kbs,Low:2024mrk,CMS:2024pts,
Chang:2024wrx,Low:2024hvn,Hu:2025bds,Sou:2025efh,Fan:2025eep,
Kowalska:2025qef,Gu:2025ijz,Nunez:2025xds,Lyu:2025eym,Peschanski:2026eei,
Afik:2026pxv,Blasone:2026ced,Low:2026evp,Banacki:2026rzl,Cao:2026zqo,Yamagishi:2026gte,
Beane:2026gkh,Zheng:2026see,Grieninger:2026fcr,Subba:2026rst,Fucilla:2026oal,Chatterjee:2026pub,Cao:2026zsa,Aoude:2026wes}.
More recently, these studies have expanded to \emph{magic} (nonstabilizerness), a
quantum resource needed to go beyond the stabilizer
framework~\cite{Bravyi:2004isx,Leone:2021rzd}, in scattering
processes~\cite{Robin:2024oqc,White:2024nuc,Liu:2025qfl,Aoude:2025jzc,
Busoni:2025dns,Gargalionis:2025iqs,Liu:2025bgw,Durupt:2025wuk,
Robin:2025dgw,Cheng:2025zaw,Nunez:2025xds,CMS:2025cim,Guo:2026yhz,
Afik:2026pxv,Antozzi:2026vdi,Gargalionis:2026onv,Busoni:2026lvp,
Cao:2026aye,Low:2026evp,Cheng:2026ktp,Li:2026udy,Alvarado:2026owd,
deLima:2026jbb,Chu:2026yxm,Li:2026zum,Chang:2026nzq,Kadam:2026srm,
Beane:2026gkh,Liu:2026gju,Chu:2026euw,White:2026jjv,Keeble:2026fdx,Shen:2026lsn,Chen:2026uve,
Pham:2026cdt,Gargalionis:2026iki,Grabarczyk:2026otg}.

Can we apply the same quantum-information perspective to interactions in the early
universe? Here we develop a framework. Cosmology offers a particularly simple starting point that is unavailable in ordinary flat-space scattering. For three massless particles with real momenta,
energy and momentum conservation in Minkowski space force the momenta to be
collinear. In de Sitter space, a late-time three-point function requires the three
spatial momenta to close into a triangle, without an analogous energy-conserving
delta function. We can therefore probe a cubic self-interaction directly, without an
exchanged particle, while continuously varying the triangle shape. Three legs also
form the minimal setting for tripartite entanglement.

Consider the inflationary graviton three-point function computed by
Maldacena~\cite{Maldacena:2002vr}. On an equilateral triangle, flipping one helicity
from the all-plus configuration reduces the magnitude of the tree-level Einstein
contribution by a factor of $81$~\cite{Maldacena:2011nz,Agrawal:2018gzp}. Yang--Mills
theory provides a natural spin-one counterpart: for gluons, the same flip reduces
the magnitude by a factor of $9$~\cite{Baumann:2020dch}. Each ratio compares just
two of the eight helicity configurations. What more is encoded in the full pattern
of relative magnitudes and phases?

To answer this question directly from the late-time Wavefunction of the Universe in
four-dimensional de Sitter space, we project the state evolved from the
Bunch--Davies vacuum onto an asymptotic three-particle basis with fixed external
momenta (and fixed colors for gluons), leaving the helicities unresolved.
Normalizing the projected state yields a pure conditional three-qubit helicity state
whose amplitudes $T_h$ depend only on the polarization pattern, independently of the
overall coupling strength.

We characterize this three-qubit helicity state using two complementary diagnostics
from quantum information theory: magic and tripartite entanglement. Magic quantifies
how far a state departs from the stabilizer states in a chosen qubit Pauli frame,
which we measure using the order-two stabilizer R\'enyi entropy
(SRE)~\cite{Leone:2021rzd}. For helicities, however, fixing the two circular
polarizations on each mode fixes the $Z_a$ axes while leaving the relative phases of
the basis vectors conventional. Changing these phases acts by local non-Clifford
phase gates that can alter the fixed-frame SRE. We
remove this ambiguity using the phase-invariant SRE $\widetilde{\mathcal{M}}_2$,
obtained by averaging the fourth Pauli moment over independent helicity phases
inside the logarithm~\cite{Chu:2026yxm,Chu:2026euw}. To probe entanglement across
all three legs directly, we use the order-two tripartite R\'enyi multi-entropy
$S_2^{(3)}$~\cite{Gadde:2022cqi,Iizuka:2025caq}.\footnote{See~\cite{Bao:2018gck,Umemoto:2018jpc,Dwivedi:2019bzh,
Bao:2019zqc,Cheng:2019aqf,Chu:2019etd,Akers:2019gcv,
Dwivedi:2020jyx,Bhattacharya:2020ymw,Harper:2020wad,
DeWolfe:2020vjp,Zou:2020bly,Bao:2021vyq,Gadde:2023zzj,
Yuan:2024yfg,Gadde:2024taa,Basak:2024uwc,Iizuka:2024pzm,
Iizuka:2025ioc,Iizuka:2025elr,Bao:2025nbz,Yuan:2025dgx,
Ju:2025eyn,Ju:2025abf,Basak:2026seh,Gadde:2026msg,Ma:2026wpv,Ma:2026frw,Ma:2026wrv,Liu:2026qnj}
for recent studies of multipartite entanglement measures.} Unlike the SRE,
$S_2^{(3)}$ is invariant under arbitrary local unitaries and requires no phase
averaging. How closely do these two diagnostics track one another as we
vary the spin and the momentum triangle?

This question admits an exact analytic answer. In a suitable
reference polarization basis, the tree-level Yang--Mills ($s=1$) and Einstein
($s=2$) amplitudes take the remarkably simple form
$(\sigma_1 k_1 + \sigma_2 k_2 + \sigma_3 k_3)^{2s}$ up to a helicity-independent
prefactor~\cite{Maldacena:2011nz,Baumann:2020dch}.\footnote{For gravitons we use the
metric parametrization $h_{ij}=a^2(e^\gamma)_{ij}$ of Ref.~\cite{Maldacena:2002vr}.
A change of field variable can introduce a contact term with a different helicity
dependence~\cite{Baumann:2020dch}.} Furthermore, Maldacena and Pimentel showed that de
Sitter isometries and spatial reflection symmetry restrict the parity-even graviton
three-point function in four dimensions to just two independent
structures~\cite{Maldacena:2011nz}. The second arises from the higher-derivative
Weyl-cubed ($W^3$) interaction~\cite{Shiraishi:2011st},\footnote{Relaxing de Sitter
boost invariance allows additional graviton three-point
structures~\cite{Cabass:2021fnw}.} which contributes exclusively to the all-plus and
all-minus helicity channels. Varying its coupling therefore alters only two of the
eight amplitudes before normalization.

Our main results are as follows.
\begin{enumerate}
\item \emph{Spin and kinematic dependence in Yang--Mills theory and Einstein
gravity:}
We derive closed-form expressions for both $\widetilde{\mathcal{M}}_2$ and
$S_2^{(3)}$ over the full simplex of momentum triangles and prove that
$\ln 2 \le S_2^{(3)} \le \frac{3}{2}\ln 2$ across all shapes for both spins. On an
equilateral triangle, the two diagnostics order spin oppositely: gravitons carry
less phase-averaged magic than gluons ($0.135$ versus $0.273$, close to the GHZ
value $\ln(8/7)\simeq 0.134$) but greater multi-entropy ($1.040$ versus $1.009$,
within $3.2\times 10^{-5}$ of the GHZ value $\frac{3}{2}\ln 2$). The two landscapes
also differ sharply across kinematics. For Yang--Mills theory,
$\widetilde{\mathcal{M}}_2$ attains its global supremum $\ln(1472/875)\simeq 0.520$
on the folded edges, whereas $S_2^{(3)}$ peaks uniquely at the equilateral centroid.
For Einstein gravity, $\widetilde{\mathcal{M}}_2$ attains its global minimum at the
equilateral triangle and rises onto three high-magic ridges reaching $\simeq 0.470$
on the folded edges, whereas $S_2^{(3)}$ is minimized in the soft limit and forms a broad near-GHZ central plateau
whose fine $10^{-6}$-level structure makes the equilateral point a shallow local
minimum surrounded by three global maxima on the isosceles lines.

\item \emph{Soft limit:}
When one momentum becomes soft, the spin dependence disappears. Both theories
approach $\widetilde{\mathcal{M}}_2 = 2\ln(8/7)$ and $S_2^{(3)} = \ln 2$, the global
infimum of $S_2^{(3)}$ for both theories (and of $\widetilde{\mathcal{M}}_2$ for
Yang--Mills theory). In this limit the conditional helicity state factorizes into a
pure linear-polarization qubit on the soft leg and a maximally entangled Bell pair
on the two hard legs.

\item \emph{Einstein--Weyl interference:}
The pure $W^3$ interaction produces a kinematics-independent GHZ state with constant
$\widetilde{\mathcal{M}}_2 = \ln(8/7)$ and $S_2^{(3)} = \frac{3}{2}\ln 2$. When
Einstein gravity and $W^3$ interfere with real amplitude ratio
$u = T^{W^3}_{+++}/T^E_{+++}$, the two diagnostics exhibit a sharp symmetry
contrast. Reversing the sign of $1+u$ is implemented by an entangling diagonal
Clifford operation that commutes with helicity rephasings; consequently,
$\widetilde{\mathcal{M}}_2$ is strictly symmetric under $1+u \to -(1+u)$, whereas
$S_2^{(3)}$ is not. On an equilateral triangle, destructive interference drives
$\widetilde{\mathcal{M}}_2$ to a global maximum $\ln(216/91)\simeq 0.864$ at exact
cancellation ($u=-1$), flanked by symmetric local minima
$3\ln(8/7)\simeq 0.401$ at $u = -1 \pm 1/81$ and symmetric secondary maxima
$\simeq 0.819$. By contrast, $S_2^{(3)}$ is not stationary at $u=-1$ and cleanly
separates the two equal-magic minima: $u=-80/81$ gives complete disentanglement into
a product state ($S_2^{(3)}=0$), whereas $u=-82/81$ gives a state locally equivalent
to GHZ ($S_2^{(3)}=\frac{3}{2}\ln 2$). As $u$ continues to decrease, $S_2^{(3)}$ stays above the GHZ benchmark, reaching a state locally equivalent to the
$W$ state~\cite{Dur:2000zz} with $S_2^{(3)} = \ln 3$ at $u=-28/27$. Achieving near
cancellation requires an effective suppression scale $\Lambda_W \simeq 1.39\,H$,
outside a controlled derivative expansion ($\Lambda_W \gg H$) where, for instance, a
$W^3$ correction of up to ten percent shifts $\widetilde{\mathcal{M}}_2$ by less
than $5\times 10^{-4}$~\cite{Maldacena:2011nz,Camanho:2014apa}; nevertheless, the
family of states remains exact for any linear combination of the two symmetry-fixed
three-point structures.
\end{enumerate}

The paper is organized as follows. Section~\ref{sec:magic}
constructs the conditional $n$-qubit helicity state by projecting the late-time
de Sitter wavefunction onto an asymptotic particle basis, reviews stabilizer states
and the phase-invariant SRE $\widetilde{\mathcal{M}}_2$, and introduces the
tripartite R\'enyi multi-entropy $S_2^{(3)}$. Section~\ref{sec:three} analyzes the
three-qubit helicity states of Yang--Mills theory and Einstein gravity across the
simplex of momentum triangles. Section~\ref{sec:weyl} derives the effects of the Weyl-cubed
interaction on $\widetilde{\mathcal{M}}_2$ and $S_2^{(3)}$. We conclude in
Section~\ref{sec:discussion}. Appendix~\ref{app:three_qubit_bound} proves the sharp
three-qubit upper bound $S_2^{(3)} \le \ln 3$ and characterizes its saturation.

\section{From helicities to qubits: magic and entanglement}
\label{sec:magic}

A cosmologist might describe a graviton three-point function by
listing its eight helicity components. A quantum information
theorist might recognize in the same eight numbers, once
normalized, the state of three qubits. This section turns that
observation into a framework, with readers from both communities
in mind.

We start from the Wavefunction of the Universe in four-dimensional
de Sitter space. Projecting it onto one gluon or graviton in each of
$n$ modes with specified momenta gives a pure $n$-qubit helicity
state. For the tree-level three-point functions studied here, its
components are those of the correlator, up to an overall constant.
We then ask two questions. How much \emph{magic} does this state
carry? The stabilizer R\'enyi entropy provides an answer, but with a
catch: it depends on the phases of the helicity states, which are
pure convention. We remove this dependence by averaging over them.
And how entangled are the three helicities? Here we use the R\'enyi
multi-entropy, and ask what it reveals about the same polarization
pattern that magic alone can miss.

\subsection{Wavefunction of the Universe for quantum information theorists}
Consider massless gluons ($s=1$) and gravitons ($s=2$) in dS$_4$. On a fixed late-time slice at conformal time $\eta_0<0$, let $\ket{\Psi}$ denote the state evolved from the Bunch--Davies vacuum. Its wavefunctional in the field basis is $\Psi[\phi]=\langle\phi|\Psi\rangle$, where $\phi_I(\vec{k})$ is a spatial Fourier mode and $I$ collects the spatial tensor indices (and, for gluons, the color index). Perturbatively, we write
\begin{equation}
    \Psi[\phi]
    =
    \mathcal{N}\exp\!\left[
    -\sum_{n=2}^{\infty}\frac{1}{n!}
    \int_{\vec{k}_1,\ldots,\vec{k}_n}
    \psi_n^{I_1\cdots I_n}(\vec{k}_1,\ldots,\vec{k}_n)
    \prod_{a=1}^{n}\phi_{I_a}(\vec{k}_a)
    \right],
    \label{eq:cosmological_wavefunction}
\end{equation}
where $\mathcal{N}$ is a normalization constant, the shorthand integral $\int_{\vec{k}_1,\ldots,\vec{k}_n}$ includes the momentum-conserving delta function, and $\psi_n$ denotes the $n$-point wavefunction coefficient.

To project $\ket{\Psi}$ onto a subspace with prescribed momenta, we adopt an asymptotic Bunch--Davies particle basis for the physical modes on the same slice, using a finite comoving box to normalize the momentum eigenstates. These basis states agree with the free Bunch--Davies Fock states up to the universal local gravitational phase discussed below. Fix $n$ distinct nonzero momenta $K=(\vec{k}_1,\ldots,\vec{k}_n)$ satisfying $\sum_{a=1}^n\vec{k}_a=0$. For gluons, we also fix the color $c_a$ of each mode and write $\mathbf c=(c_1,\ldots,c_n)$; for gravitons, $\mathbf c$ is omitted.

Let $\ket{K,\mathbf c;h}$ denote the asymptotic $n$-particle state with one quantum in each specified mode and no other excitations. Since each quantum carries two physical helicities, we label the configurations by $h=(h_1,\ldots,h_n)\in\{0,1\}^n$, with $h_a=0$ for helicity $+s$ and $h_a=1$ for helicity $-s$. The projector onto this $n$-particle subspace leaves the helicities unresolved, acting on $\ket{\Psi}$ as
\begin{equation}
 \Pi_{K,\mathbf c}\ket{\Psi}
    =
    \left(
    \sum_h\ket{K,\mathbf c;h}\bra{K,\mathbf c;h}
    \right)\ket{\Psi}
    =
    \sum_h T_h(K,\mathbf c)\ket{K,\mathbf c;h}.   
\end{equation}
Writing $\Phi_{K,\mathbf c;h}[\phi]=\langle\phi|K,\mathbf c;h\rangle$ for the basis wavefunctional, the projected helicity amplitudes are
\begin{equation}
\label{ThKc}
    T_h(K,\mathbf c)
    =
    \langle K,\mathbf c;h|\Psi\rangle
    =
    \int \mathcal D\phi\,
    \Phi_{K,\mathbf c;h}^{*}[\phi]\,\Psi[\phi].
\end{equation}
Because $T_h$ is linear in the full wavefunctional $\Psi[\phi]$ whereas $\psi_n$ appears in the expansion of $\ln\Psi[\phi]$, the helicity components of $\psi_n$ need not match $T_h$ in general. Moreover, whenever the late-time wavefunctional carries a universal local phase, $\Psi[\phi]=e^{iS_{\rm loc}[\phi]}Z[\phi]$, the same phase factor appears in the asymptotic basis states $\Phi_{K,\mathbf c;h}[\phi]=e^{iS_{\rm loc}[\phi]}Z_{K,\mathbf c;h}[\phi]$ and cancels identically in~\eqref{ThKc}, leaving $T_h(K,\mathbf c)=\int\mathcal D\phi\,Z_{K,\mathbf c;h}^{*}[\phi]\,Z[\phi]$. At tree level for $n=3$, expanding $Z[\phi]$ relative to its Gaussian free-vacuum part leaves the cubic term in $\ln Z[\phi]$ as the sole contribution capable of exciting three quanta; because each field operator creates one particle with a helicity-independent mode-function factor, $T_h$ is directly proportional to the helicity components of this finite cubic coefficient (which coincides with $\psi_3$ when no cubic local phase arises, as in Yang--Mills theory, and differs from the bare $\psi_3$ by the cancelled $\mathcal{O}(\eta_0^{-1})$ local boundary phase in Einstein gravity; see Section~\ref{sec:weyl}). For $n\ge 4$, higher-order terms in the expansion of the exponential also contribute through internal contractions, so $T_h$ involves nonlinear combinations of lower-point coefficients.

Because the distinct momenta label $n$ qubits, we identify $\ket{K,\mathbf c;h}$ with the computational basis state $\ket{h}=\ket{h_1}\otimes\cdots\otimes\ket{h_n}$. Whenever the projection is nonzero, normalizing it defines the pure conditional helicity state
\begin{equation}
    \frac{\Pi_{K,\mathbf c}\ket{\Psi}}
         {\bigl\|\Pi_{K,\mathbf c}\ket{\Psi}\bigr\|}
    \quad\longleftrightarrow\quad
    \ket{\widehat T}
    =
    \frac{\sum_h T_h\ket{h}}
         {\sqrt{\sum_h |T_h|^2}},
    \label{eq:ray}
\end{equation}
where here and below we suppress the fixed labels $(K,\mathbf c)$ on $T_h$. This exclusive projection preserves coherence across all helicity configurations; for gluons, tracing over colors instead of fixing them would generally leave the helicities in a mixed state.
\subsection{Magic and entanglement for cosmologists}
\subsubsection{Stabilizer states and stabilizer R\'enyi entropy}
\label{sec22}
Quantum information theory offers another way to look at the
same helicity state. Suppose we wanted to prepare it on a
quantum computer. What operations would we need? Even highly
entangled states can sometimes be prepared using only a
restricted set of gates known as Clifford gates. The resource
needed to go beyond this class of states is called \emph{magic}.

Once a phase convention is fixed for the two helicities on each selected mode, the basis states $\ket{0}$ and $\ket{1}$ define a qubit Pauli frame: $Z_a$ distinguishes the helicity eigenstates on mode $a$, while $X_a$ and $Y_a$ probe their coherent superpositions. Within this frame, an $n$-qubit \emph{stabilizer state} is a simultaneous eigenstate of $n$ independent, mutually commuting Pauli strings,
\begin{equation}
    P\in\{I,X,Y,Z\}^{\otimes n},
\end{equation}
uniquely determined (up to an overall phase) by its $\pm 1$ eigenvalues~\cite{Gottesman}. Equivalently, stabilizer states are the states generated from $\ket{0}^{\otimes n}$ by Clifford unitaries---transformations that map Pauli strings to Pauli strings, up to signs, under conjugation. States outside this class are \emph{nonstabilizer} states; their departure from the stabilizer set (their \emph{magic}) can be quantified by the stabilizer R\'enyi entropy (SRE)~\cite{Leone:2021rzd}.

For any normalized pure $n$-qubit state $\ket{\xi}$, the real Pauli expectation values $r_P=\bra{\xi}P\ket{\xi}$ satisfy the completeness relation
\begin{equation}
    \sum_{P\in\{I,X,Y,Z\}^{\otimes n}}r_P^2
    =
    2^n\operatorname{Tr}\bigl[(\ket{\xi}\bra{\xi})^2\bigr]
    =
    2^n.
\end{equation}
This identity allows us to define a normalized probability distribution over the $4^n$ Pauli strings,
\begin{equation}
    p_P=\frac{r_P^2}{2^n}.
\end{equation}
The SRE of order $\alpha$ is defined as the R\'enyi entropy of this distribution shifted by $-n\ln 2$:
\begin{equation}
    M_\alpha(\ket{\xi})
    =
    \frac{1}{1-\alpha}\ln\!\left(\sum_P p_P^\alpha\right)
    -n\ln 2,
    \label{eq:sre_general}
\end{equation}
for $\alpha>0$, with the case $\alpha=1$ defined by continuity.

\paragraph{\bf Properties of stabilizer R\'enyi Entropy:}
Two properties make $M_\alpha$ a faithful measure of nonstabilizerness:
\begin{enumerate}
    \item \emph{Vanishing only on stabilizer states:} Because $|r_P|\le 1$ for every Pauli string, each weight satisfies $p_P\le 2^{-n}$. For a stabilizer state, exactly $2^n$ Pauli strings saturate $|r_P|=1$ while all others vanish, so $p_P$ is uniform over a support of size $2^n$ and $M_\alpha(\ket{\xi})=0$. Conversely, if $M_\alpha(\ket{\xi})=0$, then $2^n$ Pauli strings have $\ket{\xi}$ as a $\pm 1$ eigenstate and must therefore mutually commute, identifying $\ket{\xi}$ as a stabilizer state. For any nonstabilizer state, strictly fewer than $2^n$ strings achieve $|r_P|=1$; the distribution spreads over more than $2^n$ Pauli strings with $0<p_P<2^{-n}$ on the remaining support, yielding $M_\alpha(\ket{\xi})>0$.
    \item \emph{Clifford invariance:} Conjugation by a Clifford unitary permutes the Pauli strings up to signs, leaving the multiset of probabilities $\{p_P\}$---and hence $M_\alpha$---strictly invariant.
\end{enumerate}
Throughout this work, we focus on the order-two SRE,
\begin{equation}
    M_2(\ket{\xi})=-\ln P_2(\ket{\xi}),
    \qquad
    P_2(\ket{\xi})=\frac{1}{2^n}\sum_P r_P^4.
    \label{eq:sre2}
\end{equation}

In our cosmological setting, specifying the two helicity eigenstates on each mode fixes the $Z_a$ axis of the corresponding qubit, but each helicity state remains defined only up to a phase. Changing this phase convention modifies the relative phases among the projected helicity amplitudes $T_h$ while leaving their magnitudes untouched. To see how the fixed-frame SRE responds to such rephasings, consider a three-qubit state supported equally on the all-plus and all-minus helicity configurations,
\begin{equation}
    \ket{G_\varphi}
    =
    \frac{\ket{000}+e^{i\varphi}\ket{111}}{\sqrt{2}}.
    \label{eq:ghz_phase}
\end{equation}
At $\varphi=0$, this is the standard Greenberger--Horne--Zeilinger (GHZ) state, stabilized by $Z_1Z_2$, $Z_2Z_3$, and $X_1X_2X_3$; despite its tripartite entanglement, its stabilizer R\'enyi entropy vanishes. 

Varying $\varphi$ preserves all helicity probabilities and diagonal $Z$-type expectation values, but rotates the transverse Pauli expectation values; for example,
\begin{equation}
    \langle X_1X_2X_3\rangle=\cos\varphi,
    \qquad
    \langle Y_1X_2X_3\rangle=\sin\varphi.
\end{equation}
Evaluating \eqref{eq:sre2} directly yields
\begin{equation}
    M_2(\ket{G_\varphi})
    =
    -\ln\!\left[1-\frac{1}{4}\sin^2(2\varphi)\right].
    \label{eq:ghz_sre}
\end{equation}
Thus $M_2(\ket{G_\varphi})$ vanishes whenever $\varphi$ is an integer multiple of $\pi/2$ and reaches its maximum $\ln(4/3)$ at $\varphi=\pi/4\pmod{\pi/2}$. Because $\varphi$ can be shifted arbitrarily by rephasing the helicity basis on a single mode, the same physical helicity state can carry zero magic in one Pauli frame and nonzero magic in another. This frame dependence motivates the phase-invariant measure introduced in~\cite{Chu:2026yxm,Chu:2026euw}, which we review next.

\subsubsection{Magic without a phase reference}
\label{sec:23}

As the preceding example illustrates, the SRE depends on the basis in which the quantum state is represented. In our construction, this basis freedom reflects the choice of polarization convention for each selected momentum mode.

Even after fixing the single-qubit basis on each mode to consist of the helicity eigenstates $\ket{0}$ and $\ket{1}$, each helicity state remains defined only up to an arbitrary phase. Relative to a chosen reference helicity basis, let $\theta_a$ denote the phase shift of the negative-helicity bra relative to the positive-helicity bra on mode $a$, and collect these angles into $\boldsymbol{\theta}=(\theta_1,\ldots,\theta_n)$. Up to an irrelevant overall phase common to all configurations, the projected helicity amplitudes transform as
\begin{equation}
    T_h(\boldsymbol{\theta})
    =
    e^{i\sum_{a=1}^n h_a\theta_a}
    T_h(\boldsymbol{0}),
    \label{eq:helicity_rephasing}
\end{equation}
and the corresponding helicity state becomes
\begin{equation}
    \ket{\widehat T}_{\boldsymbol{\theta}}
    =
    \frac{\sum_h T_h(\boldsymbol{\theta})\ket{h}}
    {\sqrt{\sum_h|T_h(\boldsymbol{\theta})|^2}}.
    \label{eq:rephased_helicity_state}
\end{equation}
Equivalently, rephasing the helicity basis acts on the reference state $\ket{\widehat T}_{\boldsymbol{0}}$ by a product of local diagonal phase gates, $\bigotimes_{a=1}^n\operatorname{diag}(1,e^{i\theta_a})$. Different choices of $\boldsymbol{\theta}$ therefore represent the same physical state. Nevertheless, because generic single-qubit phase gates lie outside the Clifford group, the fixed-frame SRE generally varies with $\boldsymbol{\theta}$.

To characterize the nonstabilizerness of the helicity state independently of this phase convention, we define the phase-invariant SRE of order $\alpha$ by~\cite{Chu:2026yxm,Chu:2026euw}
\begin{equation}
    \widetilde{\mathcal M}_\alpha(\widehat T)
    =
    \frac{1}{1-\alpha}
    \ln\!\left[
    \int_{[0,2\pi)^n}
    \frac{d^n\boldsymbol{\theta}}{(2\pi)^n}
    \sum_P p_P(\boldsymbol{\theta})^\alpha
    \right]
    -n\ln 2,
    \label{eq:phase_average_general}
\end{equation}
for $\alpha>0$ (with $\alpha=1$ defined by continuity), where $p_P(\boldsymbol{\theta})$ is the Pauli probability distribution of $\ket{\widehat T}_{\boldsymbol{\theta}}$. Note that the average over the $n$-torus $[0,2\pi)^n$ is performed \emph{inside} the logarithm rather than directly on $M_\alpha$. By translation invariance of the uniform measure on $[0,2\pi)^n$, changing the reference helicity basis simply shifts the integration variables and leaves $\widetilde{\mathcal M}_\alpha(\widehat T)$ manifestly invariant. For the order-two measure used throughout this work, \eqref{eq:phase_average_general} simplifies to
\begin{equation}
    \widetilde{\mathcal M}_2(\widehat T)
    =
    -\ln\!\left[
    \int_{[0,2\pi)^n}
    \frac{d^n\boldsymbol{\theta}}{(2\pi)^n}
    P_2\bigl(\ket{\widehat T}_{\boldsymbol{\theta}}\bigr)
    \right].
    \label{eq:phase_average}
\end{equation}

\subsubsection{Tripartite R\'enyi multi-entropy}
\label{sec:multi_entropy}

How much does the phase-invariant SRE reveal about the entanglement among the three helicities? To probe this entanglement directly, we use the R\'enyi multi-entropy~\cite{Gadde:2022cqi,Iizuka:2025caq}. For a normalized three-party pure state $\ket{\xi}_{ABC}$, arrange $\alpha^2$ copies ($\alpha=2,3,\ldots$) on a periodic $\alpha\times\alpha$ lattice. Let $U_A$ translate the $A$ indices by one site along the first lattice direction and $U_B$ translate the $B$ indices by one site along the other direction, leaving the $C$ indices fixed. Following the normalization of Ref.~\cite{Iizuka:2025caq}, we define
\begin{equation}
    Z_\alpha^{(3)}=\bra{\xi}^{\otimes \alpha^2}U_A U_B\ket{\xi}^{\otimes \alpha^2},
    \qquad
    S_\alpha^{(3)}=\frac{\ln Z_\alpha^{(3)}}{\alpha(1-\alpha)}.
    \label{eq:multi_replica}
\end{equation}
Despite the asymmetric appearance of this definition, the three parties enter symmetrically. Identical local basis changes applied across all copies commute with the lattice translations, so $S_\alpha^{(3)}$ is invariant under arbitrary local unitaries; in particular, it requires no averaging over helicity phases. We focus on $\alpha=2$ to compare directly with the second SRE, whereas the von Neumann limit $S^{(3)}=\lim_{\alpha\to 1}S_\alpha^{(3)}$ requires an analytic continuation in $\alpha$ that is not yet understood in general (see Refs.~\cite{Gadde:2022cqi,Penington:2022dhr,Akella:2026} for discussion).

\paragraph{Four-copy contraction.}
Labeling the sites of the $2\times 2$ lattice row by row, the two translations $U_A$ and $U_B$ at $\alpha=2$ act as $(12)(34)$ and $(13)(24)$. Since the $C$ indices are unpermuted, tracing out $C$ on each copy expresses $Z_2^{(3)}$ solely in terms of the two-qubit reduced density matrix $\rho_{AB}=\operatorname{Tr}_C\ket{\xi}\bra{\xi}$. Expanding $\rho_{AB}$ in the orthonormal Pauli basis $\sigma_\mu/\sqrt{2}$, where $(\sigma_0,\sigma_1,\sigma_2,\sigma_3)=(I,X,Y,Z)$, gives
\begin{equation}
    \rho_{AB}=\operatorname{Tr}_C\ket{\xi}\bra{\xi}
    =\frac{1}{2}\sum_{\mu,\nu=0}^3 R_{\mu\nu}\,\sigma_\mu\otimes\sigma_\nu,
    \qquad
    R_{\mu\nu}=\frac{1}{2}\langle \sigma_\mu\otimes\sigma_\nu\otimes I\rangle_\xi.
    \label{eq:multi_pauli_matrix}
\end{equation}
Each swap contracts two Pauli indices through $\operatorname{Tr}(\sigma_\mu\sigma_\nu)/2=\delta_{\mu\nu}$. Performing the four contractions around the square yields
\begin{equation}
    Z_2^{(3)}
    =\sum_{\mu,\mu',\nu,\nu'}
      R_{\mu\nu} R_{\mu\nu'} R_{\mu'\nu} R_{\mu'\nu'}
    =\operatorname{Tr}\!\left[(RR^{\mathsf T})^2\right],
    \qquad
    S_2^{(3)}=-\frac{1}{2}\ln Z_2^{(3)}.
    \label{eq:multi_pauli_trace}
\end{equation}
This representation makes the contrast with \eqref{eq:sre2} transparent. A local unitary $u_A\otimes u_B\otimes u_C$ rotates the Pauli axes of each qubit orthogonally, transforming $R\mapsto \mathcal O_A R \mathcal O_B^{\mathsf T}$ with orthogonal matrices $\mathcal O_{A,B}$ and therefore leaving $Z_2^{(3)}$ strictly invariant. By contrast, $P_2$ sums the fourth powers of individual Pauli expectation values on all three qubits; unlike the quadratic sum $\sum_P r_P^2$, this fourth-power sum is not invariant under general orthogonal rotations of the Pauli axes (only under Clifford permutations). The torus average in \eqref{eq:phase_average} restores rotational invariance in the transverse $X_a$--$Y_a$ planes while still singling out the helicity axes $Z_a$.

\paragraph{Benchmarks.}
For the GHZ family \eqref{eq:ghz_phase}, the only nonzero entries of $R$ are $R_{00}=R_{33}=1/2$. Thus $S_2^{(3)}=\tfrac{3}{2}\ln 2$ for every $\varphi$, while $M_2$ varies as in \eqref{eq:ghz_sre} and $\widetilde{\mathcal M}_2=\ln(8/7)$.\footnote{More generally, $Z_\alpha^{(3)}=2^{1-\alpha^2}$ for every integer $\alpha\ge 2$, since the replica identifications force all $\alpha^2$ copies to carry the same bit; the corresponding continuation $S_\alpha^{(3)}=\frac{1+\alpha}{\alpha}\ln 2$ gives $S^{(3)}=2\ln 2$.}

The multi-entropy also counts bipartite entanglement. Indeed, for a product state $\ket{\xi}=\ket{\chi}_{AB}\otimes\ket{c}_C$, the $2\times 2$ lattice splits into two purity contractions, giving $Z_2^{(3)}=(\operatorname{Tr}\rho_A^2)^2$ and $S_2^{(3)}=-\ln\operatorname{Tr}\rho_A^2$ (and more generally $S_\alpha^{(3)}=\frac{1}{1-\alpha}\ln\operatorname{Tr}\rho_A^\alpha$). This property directly accounts for the soft-gluon limit analyzed below.

\section{Three-qubit states}
\label{sec:three}

We begin by analyzing the tree-level three-particle helicity states of Yang--Mills theory ($s=1$) and Einstein gravity ($s=2$), prepared by projecting the late-time de Sitter wavefunction onto three external modes. Let $k_i=|\vec{k}_i|$ denote the magnitudes of the three external momenta and $E=k_1+k_2+k_3$ their total energy. As shown in Section~\ref{sec:magic}, the tree-level projected amplitudes $T_{\sigma_1\sigma_2\sigma_3}$ are directly proportional, up to helicity-independent mode-function factors, to the helicity components of the finite cubic coefficient in $\ln Z[\phi]$ (which coincides with $\psi_3$ in Yang--Mills theory and with its finite part in Einstein gravity after cancellation of the universal local phase). Using the standard expressions for massless spinning cubic wavefunction coefficients in four-dimensional de Sitter spacetime~\cite{Maldacena:2011nz,Baumann:2020dch}, one can choose a reference helicity basis\footnote{For spin one, we take the polarization vectors $\epsilon_i^\sigma=(\hat n\times\hat k_i + i\sigma\hat n)/\sqrt{2}$, where $\hat n$ is a unit vector normal to the momentum triangle. For spin two, the polarization tensors are given by $\epsilon_i^\sigma\otimes\epsilon_i^\sigma$.} in which these amplitudes take the compact form
\begin{equation}
    T_{\sigma_1\sigma_2\sigma_3}
    =
    F_s(k_1,k_2,k_3)
    \left(\sigma_1 k_1+\sigma_2 k_2+\sigma_3 k_3\right)^{2s},
    \qquad \sigma_i=\pm 1,
    \label{eq:three_point_helicity}
\end{equation}
where $F_s(k_1,k_2,k_3)$ is independent of the helicity assignment $(\sigma_1,\sigma_2,\sigma_3)$. Because $2s$ is an even integer and the momentum magnitudes $k_i$ are real, all eight helicity components share the same phase (that of $F_s$) in this basis for any nondegenerate momentum triangle. Upon normalizing the state, $F_s$ drops out up to an irrelevant overall phase, so the kinematic factor $(\sigma_1 k_1+\sigma_2 k_2+\sigma_3 k_3)^{2s}$ alone determines the normalized three-qubit conditional helicity state---and hence both its magic and its multipartite entanglement.

To parametrize the shape of the momentum triangle, we introduce the dimensionless variables
\begin{equation}
    y_i=1-\frac{2k_i}{E},
    \qquad
    y_1+y_2+y_3=1,
    \label{eq:triangle_variables}
\end{equation}
which satisfy $y_i>0$ for any nondegenerate triangle by the triangle inequality ($k_j+k_l>k_i$). Factoring out $E^{2s}$ from \eqref{eq:three_point_helicity}, the all-plus and all-minus configurations ($\sigma_1=\sigma_2=\sigma_3=\pm 1$) carry relative weight $1$, whereas the configurations with leg $i$ opposite in helicity to the other two carry relative weight $(\pm y_i)^{2s}=y_i^{2s}$. Identifying $\sigma_i=+1$ with $\ket{0}$ and $\sigma_i=-1$ with $\ket{1}$, the normalized three-qubit state in the reference basis of \eqref{eq:three_point_helicity} is
\begin{equation}
    \ket{\widehat T}_0
    =
    \frac{
        \ket{000}+\ket{111}
        +y^{2s}_1(\ket{100}+\ket{011})
        +y^{2s}_2(\ket{010}+\ket{101})
        +y^{2s}_3(\ket{001}+\ket{110})
    }{\sqrt{2(1+y^{4s}_1+y^{4s}_2+y^{4s}_3)}}.
    \label{eq:three_point_state}
\end{equation}
Here the subscript $0$ indicates the reference helicity basis ($\boldsymbol{\theta}=\boldsymbol{0}$), following the notation of Section~\ref{sec:23}. Notice also that \eqref{eq:three_point_state} is manifestly invariant under flipping all three helicities ($\ket{0}\leftrightarrow\ket{1}$), grouping the eight computational basis states into four equal-amplitude pairs.
\subsection{Magic}\label{sec31}
Although the explicit representation \eqref{eq:three_point_state} depends on our choice of reference helicity phases, $\widetilde{\mathcal M}_2$ introduced in Section~\ref{sec:23} is independent of it. Evaluating the torus average \eqref{eq:phase_average} for $\ket{\widehat T}$ yields
\begin{equation}
    e^{-\widetilde{\mathcal M}_2(\widehat T)}
    =
    \frac{7}{8}
    \left[
        6\left(\sum_{a=0}^3 p_a^2\right)^2
        -5\sum_{a=0}^3 p_a^4
        +120\prod_{a=0}^3 p_a
    \right],
    \label{eq:three_point_phase_average}
\end{equation}
where
\begin{equation}
    (p_0,p_1,p_2,p_3)
    =
    \frac{(1,y^{4s}_1,y^{4s}_2,y^{4s}_3)}{1+y^{4s}_1+y^{4s}_2+y^{4s}_3}
    \label{eq:helicity_pair_weights}
\end{equation}
are the normalized probability weights ($\sum_{a=0}^3 p_a=1$) associated with the four helicity-conjugate pairs in \eqref{eq:three_point_state}.

\begin{figure}[tbp]
 \centering
 \includegraphics[width=\linewidth]{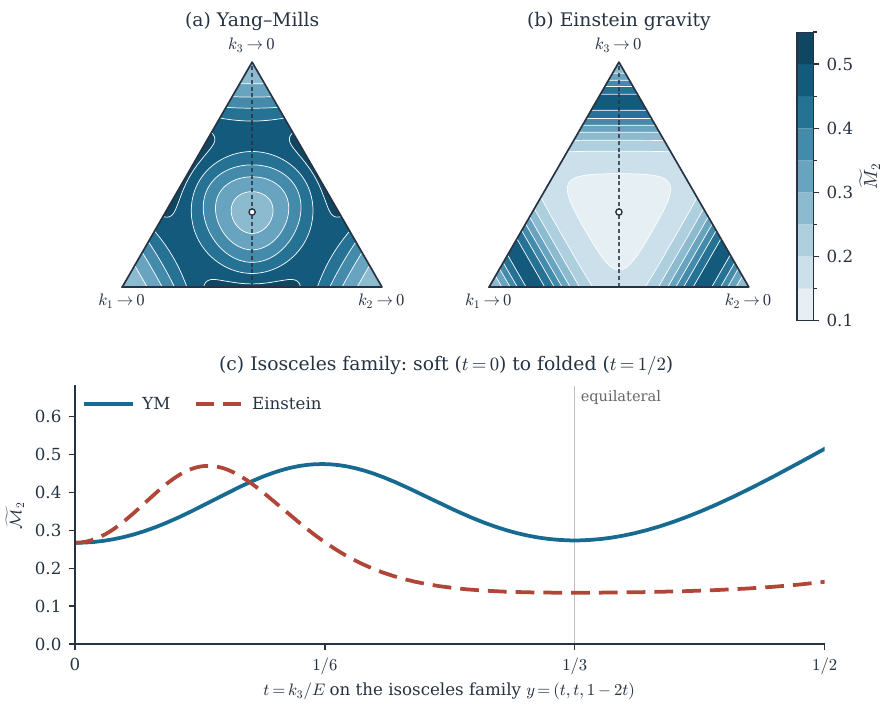}
 \caption{Three-point helicity states. (a), (b) Phase-invariant stabilizer R\'enyi entropy $\widetilde{\mathcal M}_2(\widehat T)$ \eqref{eq:three_point_phase_average} over the simplex of triangle shapes $y_i=1-2k_i/E$ (drawn with unit altitude so that $y_i$ is the perpendicular distance from the edge opposite vertex $i$). Corners correspond to soft limits and edges to folded triangles. The circle marks the equilateral triangle and the dashed line the isosceles family shown in panel (c). (c) $\widetilde{\mathcal M}_2(\widehat T)$ for Yang--Mills theory and Einstein gravity along the isosceles family $y=(t,t,1-2t)$.}
 \label{fig:three}
\end{figure}

Figure~\ref{fig:three} displays the phase-invariant SRE \eqref{eq:three_point_phase_average} over the simplex of triangle shapes \eqref{eq:triangle_variables} for Yang--Mills theory ($s=1$) and Einstein gravity ($s=2$). To read off the shape parameters $y_i$ directly from panels (a) and (b), we normalize the equilateral triangle to unit altitude. By Viviani's theorem, the sum of the perpendicular distances from any interior point to the three sides equals the altitude; each coordinate $y_i$ is therefore the perpendicular distance from the edge opposite vertex $i$, vanishing along that edge ($y_i=0$) and reaching unity at vertex $i$ ($y_i=1$).

\paragraph{Equilateral triangle.}
At the centroid of the simplex ($k_1=k_2=k_3$, so $y_1=y_2=y_3=1/3$), the all-equal-helicity components exceed the single-flipped components by a factor of $3^{2s}$---namely $9$ for Yang--Mills theory and $81$ for Einstein gravity. The corresponding pair weights \eqref{eq:helicity_pair_weights} are $p=(81,1,1,1)/84$ for $s=1$ and $p=(6561,1,1,1)/6564$ for $s=2$. Evaluating \eqref{eq:three_point_phase_average} gives
\begin{equation}
    \widetilde{\mathcal M}_2(\widehat T_{s=1})\simeq 0.273305,
    \qquad
    \widetilde{\mathcal M}_2(\widehat T_{s=2})\simeq 0.135359.
    \label{eq:equilateral_sre}
\end{equation}
In both theories, the equilateral state lies close to the two-component state \eqref{eq:ghz_phase} formed by the all-equal-helicity configurations, whose phase-invariant second SRE is $\ln(8/7)\simeq 0.133531$. Because the suppression of the single-flipped components is much stronger at spin two, the graviton state lies significantly closer to this limit than the gluon state. Note that the flat-space limit does not capture these dominant components: the $+++$ and $---$ coefficients have no pole at $E=0$, reflecting the vanishing of the corresponding on-shell three-point amplitudes.

\paragraph{Soft limit.}
Consider the limit in which leg 3 becomes soft, $k_3/E\to 0$, approaching the top vertex $(y_1,y_2,y_3)=(0,0,1)$ in Figure~\ref{fig:three}(a)--(b). In this limit, the weights \eqref{eq:helicity_pair_weights} approach $(p_0,p_1,p_2,p_3)\to(\tfrac{1}{2},0,0,\tfrac{1}{2})$, and \eqref{eq:three_point_phase_average} yields the universal soft limit
\begin{equation}
    \widetilde{\mathcal M}_2(\widehat T)
    =
    2\ln\frac{8}{7}
    \simeq 0.267063
\end{equation}
for both spins.

\paragraph{Folded limit and extremal values.}
The folded limit corresponds to an edge of the simplex, such as $y_3=0$ ($k_3=k_1+k_2$). Because the overall kinematic prefactor $F_s$ vanishes for collinear real momenta, values on the edges are understood as limits from the interior. For Yang--Mills theory ($s=1$), $\widetilde{\mathcal M}_2$ along the folded edge lies in the interval $(2\ln(8/7),\,\ln(1472/875)]\simeq(0.267063,\,0.520153]$, attaining its supremum $\ln(1472/875)$ at $y_1\simeq 0.3976$ and $y_1\simeq 0.6024$ (with a shallow local minimum $\ln(46656/27881)\simeq 0.514856$ at the symmetric midpoint $y_1=y_2=1/2$). Both endpoints of this edge range are global: $\ln(1472/875)$ is the global supremum over the entire simplex, while $2\ln(8/7)$ is the global infimum, approached in the soft limits.

For Einstein gravity ($s=2$), $\widetilde{\mathcal M}_2$ along the folded edge lies in the closed interval $[0.164294,\,0.470007]$, dropping to its folded-edge minimum $\simeq 0.164294$ at the symmetric midpoint $y_1=y_2=1/2$ and attaining its maximum $\simeq 0.470007$ at $y_1\simeq 0.1779$ and $y_1\simeq 0.8221$. This folded-edge maximum is likewise the global supremum over the entire simplex. Whenever one coordinate $y_i$ is large, the eighth-power weights $y_i^8$ strongly suppress the other two, so $\widetilde{\mathcal M}_2$ forms three nearly flat ridges cutting across the corners of the simplex along the lines where a single coordinate is near $0.8221$ ($y_1\simeq 0.8221$, $y_2\simeq 0.8221$, or $y_3\simeq 0.8221$). Along each ridge, $\widetilde{\mathcal M}_2$ stays close to $\ln(8/5)\simeq 0.470004$ in the interior and rises by only $\sim 3.3\times 10^{-6}$ where the ridge meets the folded edges. By contrast, the folded-edge minimum $\simeq 0.164294$ is not the global minimum over the simplex; instead, the global minimum is attained in the interior at the equilateral triangle \eqref{eq:equilateral_sre}.

\subsection{Tripartite entanglement}
\label{sec:three_multi}

We now evaluate the order-two tripartite R\'enyi multi-entropy $S_2^{(3)}(\widehat T)$ defined in Section~\ref{sec:multi_entropy} for the three-qubit state~\eqref{eq:three_point_state}. Because $S_2^{(3)}$ is invariant under arbitrary local unitaries, we may work directly in the reference basis $\ket{\widehat T}_0$ without phase averaging. Evaluating the two-qubit correlation matrix $R_{\mu\nu}=\frac{1}{2}\langle\sigma_\mu\otimes\sigma_\nu\otimes I\rangle$ in~\eqref{eq:multi_pauli_matrix} gives a block-diagonal matrix whose nonzero entries are
\begin{equation}
\label{Rmat}
\begin{split}
    R_{00}=&\frac{1}{2},
    \quad
    R_{10}=\frac{\ell_1}{2},
    \quad
    R_{01}=\frac{\ell_2}{2},
    \quad
    R_{11}=\frac{\ell_3}{2},\\
    R_{22}=&\sqrt{p_1 p_2}-\sqrt{p_0 p_3},
    \quad
    R_{33}=\frac{p_0+p_3-p_1-p_2}{2},    
\end{split}
\end{equation}
where $p_a$ are the helicity-pair weights~\eqref{eq:helicity_pair_weights} and $\ell_i=2(\sqrt{p_0 p_i}+\sqrt{p_j p_k})$ (for $\{i,j,k\}=\{1,2,3\}$). Substituting (\ref{Rmat}) into the four-copy trace~\eqref{eq:multi_pauli_trace} yields a compact, manifestly permutation-symmetric expression for the multi-entropy:
\begin{equation}
    e^{-2 S_2^{(3)}(\widehat T)}
    =
    Z_2^{(3)}(\widehat T)
    =
    \frac{1+\ell_1^4+\ell_2^4+\ell_3^4+4\,\ell_1\ell_2\ell_3}{8}.
    \label{eq:three_point_multi_entropy}
\end{equation}

Two universal bounds follow immediately from~\eqref{eq:three_point_multi_entropy}. First, because $y_i^{2s}\ge 0$ implies $\ell_i\ge 0$ everywhere on the simplex, every term in $\ell_1^4+\ell_2^4+\ell_3^4+4\ell_1\ell_2\ell_3$ is nonnegative, giving $Z_2^{(3)}(\widehat T)\ge 1/8$ and hence $S_2^{(3)}(\widehat T)\le \frac{3}{2}\ln 2$. This upper bound corresponds to the GHZ value discussed in Section \ref{sec:multi_entropy}.\footnote{For general three-qubit states, $S_2^{(3)}$ can exceed the GHZ value $\frac{3}{2}\ln 2$.} Second, across the entire momentum simplex, the inequality $\sum_{i=1}^3\ell_i\le 1$ is satisfied. Using $0\le y_i^{2s}\le y_i^2$ and $(y_1+y_2+y_3)^2=1$, we have $1-\sum_iy^{2s}_i\ge 1-\sum_i y_i^2=2\sum_{i<j} y_i y_j\ge 0$ and $y^{2s}_iy^{2s}_j\le y_i^2 y_j^2$. Combining these inequalities gives
\begin{equation}
\begin{split}
    \left(1+\sum_{i=1}^3y_i^{4s}\right)\!\left(1-\sum_{i=1}^3\ell_i\right)
    =&
    \left(1-\sum_{i=1}^3y^{2s}_i\right)^2
    -4\sum_{1\le i<j\le 3}y^{2s}_iy^{2s}_j\\
    \ge&
    4\!\left(\sum_{1\le i<j\le 3} y_i y_j\right)^2
    -4\sum_{1\le i<j\le 3} y_i^2 y_j^2\\
    =&
    8\,y_1 y_2 y_3\\
    \ge &0,    
\end{split}
    \label{eq:bloch_sum_bound}
\end{equation}
where the last equality again uses $y_1+y_2+y_3=1$. For Yang--Mills theory ($s=1$), the first inequality is exact and equality holds along the folded edges ($y_1 y_2 y_3=0$); for Einstein gravity ($s=2$), the inequality is strict everywhere away from the soft corners. Since $0\le\ell_i\le 1$, it follows that
\begin{equation}
    \sum_{i=1}^3\ell_i^4+4\,\ell_1\ell_2\ell_3
    \le
    \sum_{i=1}^3\ell_i^3+4\,\ell_1\ell_2\ell_3
    \le
    (\ell_1+\ell_2+\ell_3)^3
    \le 1,
\end{equation}
which yields $Z_2^{(3)}(\widehat T)\le 1/4$ and therefore
\begin{equation}
    \ln 2 \le S_2^{(3)}(\widehat T) \le \frac{3}{2}\ln 2
    \label{eq:multi_entropy_bounds}
\end{equation}
for all triangle shapes and both spins.

\begin{figure}[tbp]
 \centering
 \includegraphics[width=\linewidth]{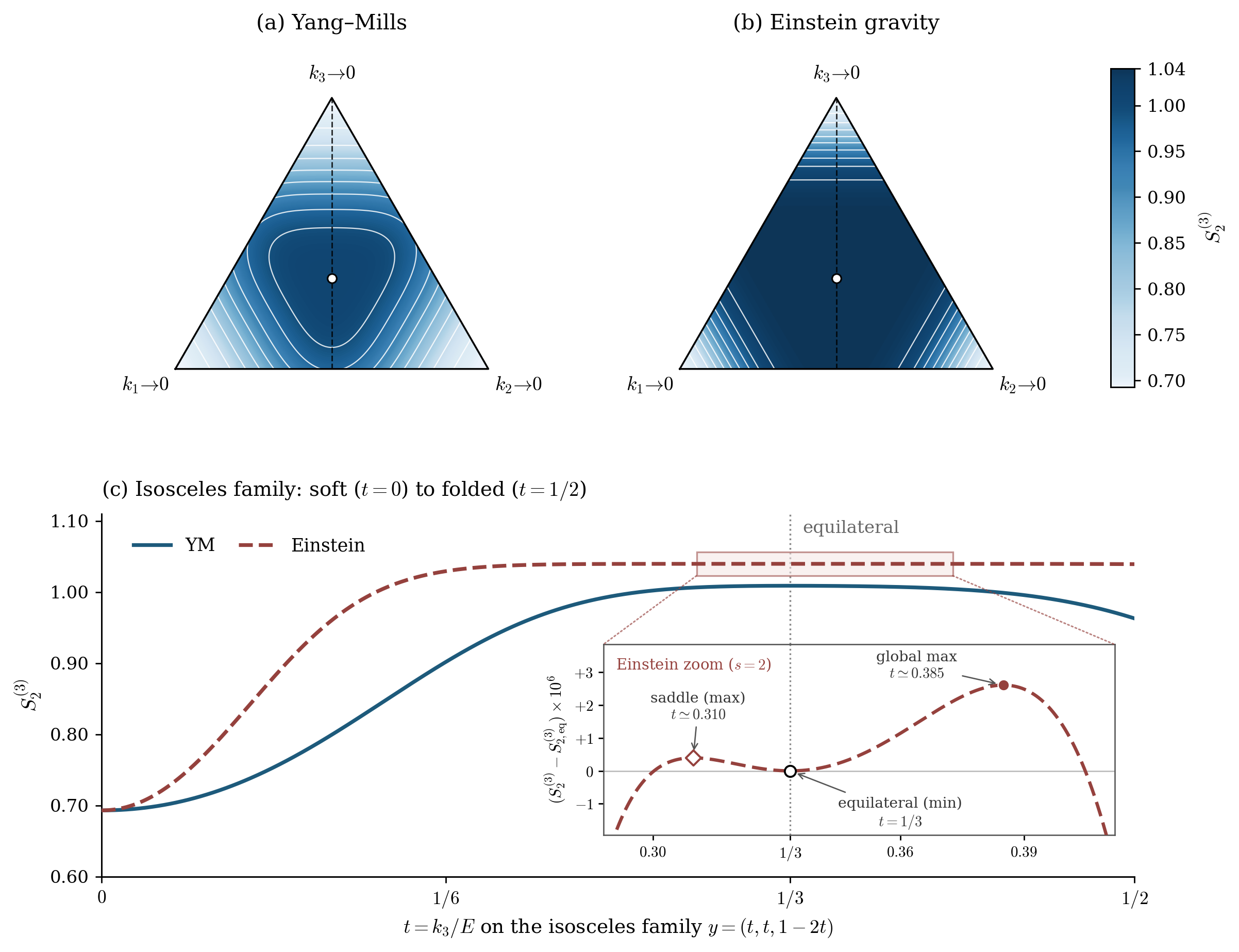}
 \caption{Tripartite second R\'enyi multi-entropy $S_2^{(3)}(\widehat T)$ of the de Sitter three-point helicity states across the momentum simplex $y_1+y_2+y_3=1$ for (a) Yang--Mills theory ($s=1$) and (b) Einstein gravity ($s=2$); white circles mark the equilateral centroid and dashed vertical lines indicate the isosceles slice $y=(t,t,1-2t)$. (c) Profile of $S_2^{(3)}$ along the isosceles family from the soft limit ($t=0$) to the folded midpoint ($t=1/2$). The inset magnifies the boxed Einstein-gravity ($s=2$) plateau in terms of $(S_2^{(3)}-S_{2,\mathrm{eq}}^{(3)})\times 10^6$, resolving the 2D saddle ($t\simeq 0.310$), the shallow equilateral local minimum ($t=1/3$), and the global maximum ($t\simeq 0.385$).}
 \label{fig:three_multi}
\end{figure}

Figure~\ref{fig:three_multi} plots $S_2^{(3)}(\widehat T)$ from~\eqref{eq:three_point_multi_entropy} over the simplex of triangle shapes~\eqref{eq:triangle_variables} and along the isosceles family $y=(t,t,1-2t)$, in direct analogy with Figure~\ref{fig:three}.

\paragraph{Equilateral triangle.}
At the centroid of the simplex ($y_1=y_2=y_3=1/3$), $\ell_1=\ell_2=\ell_3=\ell$, with $\ell=5/21$ for Yang--Mills theory ($s=1$) and $\ell=41/1641$ for Einstein gravity ($s=2$). Equation~\eqref{eq:three_point_multi_entropy} simplifies to $Z_2^{(3)}=(1+4\ell^3+3\ell^4)/8$, yielding
\begin{equation}
    S_2^{(3)}(\widehat T_{s=1})
    =
    \frac{1}{2}\ln\frac{21609}{2873}
    \simeq 1.008877,
    \qquad
    S_2^{(3)}(\widehat T_{s=2})
    \simeq 1.039689.
    \label{eq:equilateral_multi}
\end{equation}
For both spins, the equilateral state lies close to the GHZ benchmark $\frac{3}{2}\ln 2\simeq 1.039721$, with Einstein gravity approaching this bound to within $3.2\times 10^{-5}$. Comparing~\eqref{eq:equilateral_multi} with~\eqref{eq:equilateral_sre} shows that the ordering between gluons and gravitons is reversed relative to the phase-invariant SRE: gravitons carry greater tripartite entanglement, yet less magic.

\paragraph{Soft limit.}
As leg 3 becomes soft, $k_3/E\to 0$, approaching the top vertex $(y_1,y_2,y_3)=(0,0,1)$ in Figure~\ref{fig:three_multi}(a)--(b), the weights~\eqref{eq:helicity_pair_weights} approach $(p_0,p_1,p_2,p_3)\to(\tfrac{1}{2},0,0,\tfrac{1}{2})$, so $(\ell_1,\ell_2,\ell_3)\to(0,0,1)$. Equation~\eqref{eq:three_point_multi_entropy} gives the universal soft limit
\begin{equation}
    S_2^{(3)}(\widehat T)
    =
    \ln 2
    \simeq 0.693147
    \label{eq:soft_multi}
\end{equation}
for both spins. This value has a direct physical interpretation from the biseparability benchmark of Section~\ref{sec:multi_entropy}: in the soft limit ($y_1,y_2\to 0$, $y_3\to 1$), the three-point state~\eqref{eq:three_point_state} factorizes as
\begin{equation}
    \ket{\widehat T}_0
    \longrightarrow
    \frac{\ket{00}+\ket{11}}{\sqrt{2}}_{12}
    \otimes
    \frac{\ket{0}+\ket{1}}{\sqrt{2}}_3.
\end{equation}
The soft particle disentangles into a pure linear-polarization state, leaving the two hard particles in a maximally entangled Bell pair with $\operatorname{Tr}\rho_1^2=1/2$, so $S_2^{(3)}=-\ln\operatorname{Tr}\rho_1^2=\ln 2$. Perturbing away from the soft corner by $1-y_3=\epsilon\ll 1$ gives $S_2^{(3)}=\ln 2+2s^2\epsilon^2+O(\epsilon^3)$ in every interior direction.

\paragraph{Folded limit and extremal values.}
Along a folded edge such as $y_3=0$ ($k_3=k_1+k_2$), $S_2^{(3)}$ rises monotonically from the soft-limit infimum $\ln 2\simeq 0.693147$ at the corners to a single maximum at the symmetric midpoint $y_1=y_2=1/2$, without the double-peaked structure seen in $\widetilde{\mathcal M}_2$. For Yang--Mills theory ($s=1$), the folded-edge midpoint has $\ell_1=\ell_2=4/9$ and $\ell_3=1/9$, so $S_2^{(3)}$ spans the interval $(\ln 2,\,\tfrac{1}{2}\ln(2916/425)]\simeq(0.693147,\,0.962939]$ along the edge. Unlike $\widetilde{\mathcal M}_2$, which attains its global supremum on the folded edge, $S_2^{(3)}$ for Yang--Mills theory attains its unique global maximum in the interior at the equilateral triangle~\eqref{eq:equilateral_multi}.

For Einstein gravity ($s=2$), the folded-edge midpoint has $\ell_1=\ell_2=16/129$ and $\ell_3=1/129$, so $S_2^{(3)}$ spans $(\ln 2,\,1.039246]$ along the folded edge. Across the broad central interior of the simplex, the eighth-power suppression of subleading helicities creates an almost flat plateau hovering just below the GHZ bound $\frac{3}{2}\ln 2\simeq 1.039721$, and the prominent high-magic ridges near $y_i\simeq 0.8221$ in Figure~\ref{fig:three}(b) have no counterpart in $S_2^{(3)}$. Rather than peaking at the centroid, however, this central plateau carries fine structure at the $10^{-6}$ level: the equilateral triangle~\eqref{eq:equilateral_multi} ($S_2^{(3)}\simeq 1.0396890$) is a very shallow local minimum surrounded by three global maxima on the isosceles lines near $y\simeq(0.3850,0.3850,0.2299)$ and its permutations ($S_2^{(3)}\simeq 1.0396916$, higher by $\sim 2.6\times 10^{-6}$), together with three saddle points near $y\simeq(0.3098,0.3098,0.3804)$ and its permutations ($S_2^{(3)}\simeq 1.0396894$, higher by $\sim 4.0\times 10^{-7}$). Moving along the isosceles slice from the equilateral centroid toward the soft corner, $S_2^{(3)}$ therefore increases slightly to the saddle point at $t\simeq 0.3098$ before decreasing monotonically down to $\ln 2$ as $t\to 0$ (see Figure \ref{fig:three_multi}(c)). 

Taken together, Figures~\ref{fig:three} and~\ref{fig:three_multi} demonstrate that the nonstabilizerness of de Sitter three-qubit states is not a simple proxy for their tripartite entanglement: while $S_2^{(3)}$ remains near its GHZ maximum across the central interior and drops toward the bipartite soft corners, $\widetilde{\mathcal M}_2$ is suppressed near the equilateral GHZ regime and enhanced in intermediate kinematic regions where multiple helicity channels interfere.
\section{$W^3$ corrections}
\label{sec:weyl}
We now examine how higher-derivative corrections to Einstein gravity modify both the magic and the tripartite entanglement of the three-graviton helicity state. In dS$_4$, de Sitter isometries and spatial reflection symmetry restrict the cubic graviton wavefunction coefficient to just two independent structures~\cite{Maldacena:2011nz}: the leading contribution from the Einstein--Hilbert action, and a single higher-derivative contribution generated by the Weyl-cubed interaction,
\begin{equation}
    S_{W^3}
    =
    \frac{c_W}{\Lambda^2}
    \int d^4x\,\sqrt{-g}\,
    W^{ab}{}_{cd}W^{cd}{}_{mn}W^{mn}{}_{ab},
    \label{eq:weyl_cubed_action}
\end{equation}
where $W^{ab}{}_{cd}$ is the Weyl tensor, $c_W$ is a dimensionless coupling, and $\Lambda$ is the energy scale suppressing this higher-derivative operator.

Whereas Einstein gravity populates all eight helicity configurations, the Weyl-cubed interaction contributes exclusively to the all-plus and all-minus components~\cite{Maldacena:2011nz}. In the reference helicity basis of Section~\ref{sec31}, reflection symmetry equates these two amplitudes, so their common kinematic factor cancels upon normalization. Regardless of the momentum triangle, the normalized pure $W^3$ state in this reference basis coincides with the GHZ state,
\begin{equation}
    \ket{\widehat T_{W^3}}_0
    =
    \frac{\ket{000}+\ket{111}}{\sqrt{2}}.
    \label{eq:weyl_cubed_state}
\end{equation}

When both interactions are present, they interfere in the all-equal-helicity channels while leaving the mixed-helicity components untouched. Let $T^{\rm E}$ and $T^{W^3}$ denote the Einstein and Weyl-cubed contributions to the projected three-graviton amplitudes, including their respective couplings. Their relative strength in the all-equal-helicity channels is captured by the dimensionless ratio
\begin{equation}
    u
    =
    \frac{T^{W^3}_{+++}}{T^{\rm E}_{+++}}
    =
    \frac{T^{W^3}_{---}}{T^{\rm E}_{---}},
    \label{eq:weyl_ratio}
\end{equation}
where the second equality follows from spatial reflection symmetry. Because both contributions share the same external polarization factors, $u$ is independent of the helicity phase convention. Using the explicit finite cubic graviton wavefunction coefficients of Ref.~\cite{Maldacena:2011nz}, this ratio evaluates to
\begin{equation}
    u
    =
    -46080\,
    \frac{c_W H^4}{M_{\rm Pl}^2\Lambda^2}
    \frac{(k_1k_2k_3)^3}
    {E^6\left[
        E^3-E(k_1k_2+k_2k_3+k_3k_1)-k_1k_2k_3
    \right]},
    \label{eq:weyl_ratio_general}
\end{equation}
where $H$ is the de Sitter Hubble scale and $M_{\rm Pl}$ is the reduced Planck mass. Because the momentum factor is strictly positive for all nondegenerate triangles, a positive coupling $c_W>0$ produces destructive interference ($u<0$) between the two contributions.

Since the $W^3$ term modifies only the all-plus and all-minus amplitudes, the combined helicity state follows directly from the Einstein state~\eqref{eq:three_point_state} by scaling the coefficients of $\ket{000}$ and $\ket{111}$ by $1+u$:
\begin{equation}
\begin{split}
    \ket{\widehat T(u)}_0
    =
    \frac{1}{\sqrt{
        2\left[(1+u)^2+
        y^8_1+y^8_2+y^8_3\right]
    }}\Big[&
        (1+u)(\ket{000}+\ket{111})
        +y^4_1(\ket{100}+\ket{011})
        \\
        &+y^4_2(\ket{010}+\ket{101})
        +y^4_3(\ket{001}+\ket{110})\Big]
    .
\end{split}
    \label{eq:einstein_weyl_state}
\end{equation}
In the following two subsections, we analyze how this gravitational interference reshapes the phase-invariant SRE $\widetilde{\mathcal M}_2$ and R\'enyi multi-entropy $S_2^{(3)}$, uncovering a striking contrast between their symmetries and extremal regimes.

A subtlety arises as $\eta_0\to 0^-$ because the cubic Einstein--Hilbert time integral generates a purely imaginary $\mathcal{O}(\eta_0^{-1})$ divergence in $\psi_3$, whereas the Weyl-cubed interaction ($\sqrt{-g}\,W^3\propto \eta^2$) yields a finite, real contribution. In four-dimensional de Sitter gravity, however, this divergence comes precisely from the cubic piece $S_{\rm loc}^{(3)}$ of the universal expanding-branch Wheeler--DeWitt phase in $\Psi[q]=e^{iS_{\rm loc}[q]}Z[q]$, where $S_{\rm loc}[q]=M_{\rm Pl}^2\int d^3x\,\sqrt{q}\,\bigl(-2H+R[q]/(2H)\bigr)$ is fixed solely by the gravitational constraints~\cite{Chakraborty:2023wdw} and is unaltered by $W^3$. Just as the quadratic phase $e^{iS_{\rm loc}^{(2)}}$ drops out of free Bunch--Davies overlaps, projecting $\ket{\Psi}$ onto asymptotic three-graviton reference states carrying the same universal phase $e^{iS_{\rm loc}[q]}$ cancels the divergent $e^{iS_{\rm loc}^{(3)}}$ factor identically between bra and ket, reducing the inner product to $\langle\Phi|\Psi\rangle=\int\mathcal{D}q\,Z_\Phi^*[q]Z[q]$ (see~\eqref{ThKc} and the subsequent discussion). Consequently, the projected amplitudes $T_h$ depend solely on the finite wavefunction $Z[q]$ (matching $\mathrm{Re}\,\psi_3$) and yield the strictly real interference ratio~\eqref{eq:weyl_ratio_general}.

\subsection{Magic}
\label{subsec:weyl_magic}

For the pure Weyl-cubed interaction, the reference-basis state~\eqref{eq:weyl_cubed_state} is a stabilizer (GHZ) state. With the helicity basis phases left unspecified, however, its phase-invariant SRE is
\begin{equation}
    \widetilde{\mathcal M}_2(\widehat T_{W^3})
    =
    \ln\frac{8}{7}
    \simeq 0.133531.
    \label{eq:weyl_cubed_magic}
\end{equation}
In contrast to Einstein gravity, whose magic varies across the simplex of triangle shapes, the pure Weyl-cubed interaction carries a constant, kinematics-independent magic.

Because the combined state~\eqref{eq:einstein_weyl_state} preserves the four-pair structure of~\eqref{eq:three_point_state}, its phase-invariant SRE is still given by~\eqref{eq:three_point_phase_average}, with the updated pair weights
\begin{equation}
    (p_0,p_1,p_2,p_3)
    =
    \frac{
        \bigl((1+u)^2,y^8_1,y^8_2,y^8_3\bigr)
    }
    {(1+u)^2+y^8_1+y^8_2+y^8_3}.
    \label{eq:einstein_weyl_weights}
\end{equation}
This expression remains valid even when $1+u<0$: reversing the signs of $\ket{000}$ and $\ket{111}$ relative to the other six basis states is implemented by the diagonal Clifford operator $-Z_1 Z_2 Z_3\,\mathrm{CZ}_{12}\mathrm{CZ}_{23}\mathrm{CZ}_{31}$, which commutes with local helicity rephasings and therefore leaves the SRE unchanged in every helicity basis, as well as its phase-invariant value $\widetilde{\mathcal M}_2$.

\paragraph{Equilateral triangle.}
To illustrate the effect of interference, we specialize to the equilateral configuration $k_1=k_2=k_3$. In this case, \eqref{eq:weyl_ratio_general} simplifies to
\begin{equation}
    u
    =
    -\frac{5120}{1377}\,
    \frac{c_W H^4}{M_{\rm Pl}^2\Lambda^2}.
    \label{eq:weyl_ratio_equilateral}
\end{equation}
Introducing the rescaled parameter $\rho=81(1+u)$, the helicity state~\eqref{eq:einstein_weyl_state} reduces to
\begin{equation}
    \ket{\widehat T_\rho}_0
    =
    \frac{
        \rho(\ket{000}+\ket{111})
        +\ket{001}+\ket{010}+\ket{011}
        +\ket{100}+\ket{101}+\ket{110}
    }{\sqrt{2(\rho^2+3)}},
    \label{eq:equilateral_weyl_state}
\end{equation}
where pure Einstein gravity corresponds to $\rho=81$ and the pure Weyl-cubed state is recovered as $|\rho|\to\infty$. The pair weights become $(p_0,p_1,p_2,p_3)=(\rho^2,1,1,1)/(\rho^2+3)$, and substituting them into~\eqref{eq:three_point_phase_average} yields
\begin{equation}
    e^{-\widetilde{\mathcal M}_2(\widehat T_\rho)}
    =
    \frac{7}{8}\,
    \frac{
        \rho^8+36\rho^4+120\rho^2+39
    }{(\rho^2+3)^4}.
    \label{eq:equilateral_weyl_magic}
\end{equation}

\begin{figure}[tbp]
 \centering
 \includegraphics[width=\linewidth]{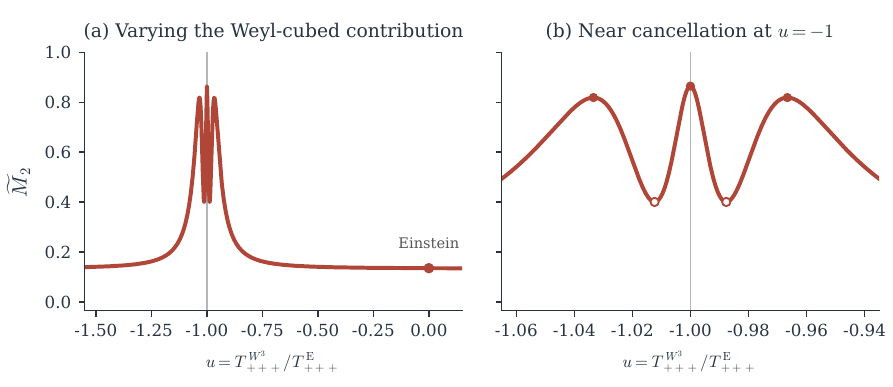}
 \caption{Phase-invariant stabilizer R\'enyi entropy $\widetilde{\mathcal M}_2$ of the equilateral three-graviton helicity state in the presence of the Weyl-cubed interaction. (a) Dependence on the relative Weyl-cubed amplitude $u$, with $u=0$ corresponding to pure Einstein gravity. (b) Enlargement of the region near $u=-1$, where the Einstein and Weyl-cubed contributions to the all-plus and all-minus components cancel. Filled and open circles mark local maxima and minima, respectively.}
 \label{fig:mixing}
\end{figure}

Figure~\ref{fig:mixing} plots the resulting phase-invariant magic~\eqref{eq:equilateral_weyl_magic} as a function of $u$. Moving away from pure Einstein gravity ($u=0$) toward negative $u$, destructive interference erodes the dominant all-equal-helicity components, pulling the state away from the near-GHZ regime. The magic rises steadily and develops a sharp, symmetric nonmonotonic profile around $u=-1$, where the Einstein and Weyl-cubed contributions to the all-equal-helicity components cancel:
\begin{itemize}
    \item \emph{Exact cancellation ($u=-1$, $\rho=0$).} The all-equal-helicity amplitudes vanish completely, leaving an equal superposition of the six mixed-helicity states,
    \begin{equation}
        \ket{\widehat T_{\rho=0}}_0
        =
        \frac{
            \ket{001}+\ket{010}+\ket{011}
            +\ket{100}+\ket{101}+\ket{110}
        }{\sqrt{6}}.
        \label{eq:weyl_cancellation_state}
    \end{equation}
    Here the phase-invariant magic attains its global maximum within the equilateral family,
    \begin{equation}
        \left.
        \widetilde{\mathcal M}_2(\widehat T_\rho)
        \right|_{\rho=0}
        =
        \ln\frac{216}{91}
        \simeq 0.864419,
        \label{eq:weyl_maximum_magic}
    \end{equation}
    more than six times larger than the magic of either pure interaction alone.
    \item \emph{Secondary maxima.} Flanking the central peak are two symmetric local maxima at
    \begin{equation}
        \rho
        =
        \pm\sqrt{\frac{5+\sqrt{93}}{2}},
        \qquad
        u\simeq -1\pm 0.033406,
        \label{eq:weyl_local_maxima}
    \end{equation}
    where $\widetilde{\mathcal M}_2\simeq 0.818590$.
    \item \emph{Local minima.} Between the central peak and each secondary maximum lies a local minimum at
    \begin{equation}
        \rho=\pm 1,
        \qquad
        u=-1\pm\frac{1}{81},
        \label{eq:weyl_local_minima}
    \end{equation}
    where all eight helicity components have equal magnitude and
    \begin{equation}
        \widetilde{\mathcal M}_2(\widehat T_{\rho=\pm 1})
        =
        3\ln\frac{8}{7}
        \simeq 0.400594.
    \end{equation}
    \item \emph{Weyl-cubed limit ($|u|\to\infty$).} When the $W^3$ contribution dominates, the mixed-helicity components become negligible, the state approaches~\eqref{eq:weyl_cubed_state}, and $\lim_{|u|\to\infty}\widetilde{\mathcal M}_2(\widehat T(u))=\ln(8/7)$.
\end{itemize}

\subsection{Tripartite entanglement}
\label{subsec:weyl_multi}

We now perform the analogous analysis for the tripartite second R\'enyi multi-entropy $S_2^{(3)}$. For the pure Weyl-cubed interaction, the state~\eqref{eq:weyl_cubed_state} is the GHZ state for every momentum configuration, giving the constant, kinematics-independent value
\begin{equation}
    S_2^{(3)}(\widehat T_{W^3})
    =
    \frac{3}{2}\ln 2
    \simeq 1.039721.
    \label{eq:weyl_cubed_multi}
\end{equation}

For the combined state~\eqref{eq:einstein_weyl_state}, the second R\'enyi multi-entropy retains the same form as~\eqref{eq:three_point_multi_entropy}, with $\ell_i$ now evaluated using the modified weights~\eqref{eq:einstein_weyl_weights}:
\begin{equation}
    \ell_i
    =
    \frac{2\bigl[(1+u)y_i^4 + y_j^4 y_k^4\bigr]}
    {(1+u)^2 + y_1^8 + y_2^8 + y_3^8},
    \qquad
    \{i,j,k\}=\{1,2,3\}.
    \label{eq:einstein_weyl_signed_bloch}
\end{equation}
Crucially, unlike $\widetilde{\mathcal M}_2$, $S_2^{(3)}(\widehat T(u))$ is \emph{not} symmetric under $1+u\to -(1+u)$: whereas the diagonal Clifford gate $-Z_1 Z_2 Z_3\,\mathrm{CZ}_{12}\mathrm{CZ}_{23}\mathrm{CZ}_{31}$ preserves magic, its controlled-$Z$ factors are entangling unitaries that alter tripartite entanglement. When $1+u<0$, the components $\ell_i$ can turn negative; whenever $\ell_1\ell_2\ell_3<0$, the cubic term in~\eqref{eq:three_point_multi_entropy} becomes negative and allows $Z_2^{(3)}$ to dip below the GHZ value $1/8$, pushing $S_2^{(3)}$ \emph{above} the GHZ benchmark $\frac{3}{2}\ln 2$ that bounded pure Yang--Mills theory and pure Einstein gravity.

\paragraph{Equilateral triangle.}
Specializing again to the equilateral configuration~\eqref{eq:weyl_ratio_equilateral}--\eqref{eq:equilateral_weyl_state} with $\rho=81(1+u)$, the three components $l_i$ take the common value
\begin{equation}
    l(\rho)
    =
    \frac{2(\rho+1)}{\rho^2+3},
    \label{eq:equilateral_weyl_bloch}
\end{equation}
which ranges over $[-1/3,1]$, attaining its global minimum $l=-1/3$ at $\rho=-3$ and its global maximum $l=1$ at $\rho=1$. Substituting~\eqref{eq:equilateral_weyl_bloch} into~\eqref{eq:three_point_multi_entropy} yields
\begin{equation}
    Z_2^{(3)}(\widehat T_\rho)
    =
    \frac{1+4l^3+3l^4}{8}
    =
    \frac{(\rho^2+2\rho+5)^2(\rho^4-4\rho^3+14\rho^2+12\rho+9)}
    {8(\rho^2+3)^4}.
    \label{eq:equilateral_weyl_multi}
\end{equation}
Because $\frac{d}{dl}(1+4l^3+3l^4)=12\,l^2(1+l)\ge 0$ throughout $l\in[-1/3,1]$ (vanishing only at the inflection point $l=0$), $S_2^{(3)}(\widehat T_\rho)$ is a strictly decreasing function of $l$. The physical origin of every stationary point is transparent in the local Hadamard basis: applying $H^{\otimes 3}$ to~\eqref{eq:equilateral_weyl_state} gives the four-term even-parity state
\begin{equation}
    H^{\otimes 3}\ket{\widehat T_\rho}_0
    =
    \frac{
        (\rho+3)\ket{000}
        +(\rho-1)\bigl(\ket{011}+\ket{101}+\ket{110}\bigr)
    }{2\sqrt{\rho^2+3}}.
    \label{eq:equilateral_weyl_hadamard}
\end{equation}
\begin{figure}[t]
\centering
\includegraphics[width=\textwidth]{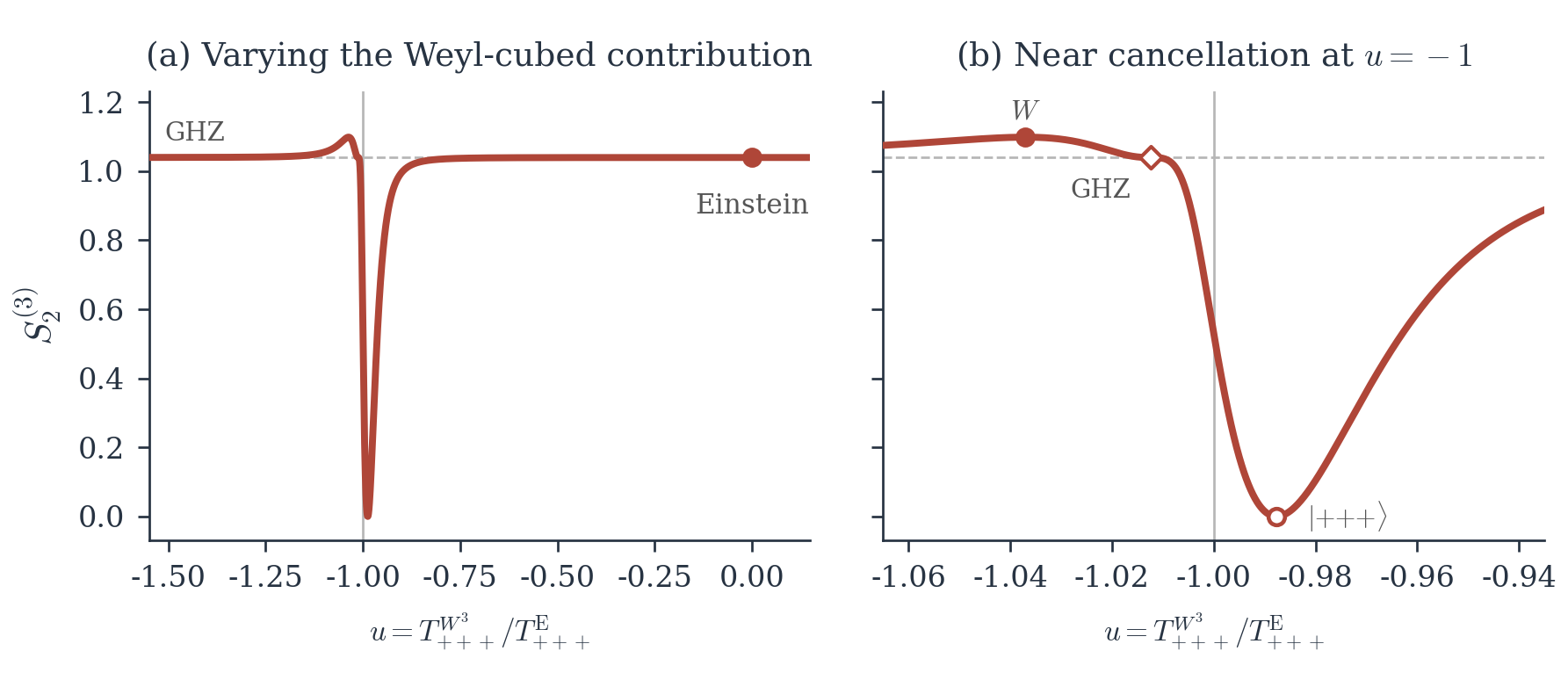}
\caption{The second R\'enyi multi-entropy $S_2^{(3)}(\widehat{T}_\rho)$ as a function of the Weyl-cubed-to-Einstein ratio $u = T_{+++}^{W^3}/T_{+++}^{\rm E}$ on the equilateral configuration. (a) Wide view showing the near-GHZ plateau away from cancellation, with the pure Einstein value ($u=0$) marked. (b) Zoom around exact cancellation ($u=-1$), highlighting the $W$-state global maximum at $u=-28/27$ (filled circle, $S_2^{(3)}=\ln 3$), the GHZ inflection point at $u=-82/81$ (open diamond, $S_2^{(3)}=\tfrac{3}{2}\ln 2$), and the separable $\ket{+++}$ global minimum at $u=-80/81$ (open circle, $S_2^{(3)}=0$). The dashed line indicates the GHZ value $\tfrac{3}{2}\ln 2$.}
\label{fig:mixing-multi-entropy}
\end{figure}

Figure~\ref{fig:mixing-multi-entropy} plots the tripartite entanglement as a function of $u$. Moving away from pure Einstein gravity ($u=0$, $\rho=81$) toward negative $u$, destructive interference initially destroys tripartite entanglement completely before driving the state across the GHZ benchmark and all the way to the universal three-qubit maximum:
\begin{itemize}
    \item \emph{Complete disentanglement ($\rho=1$, $u=-80/81$).} The second term of~\eqref{eq:equilateral_weyl_hadamard} vanishes identically, leaving $H^{\otimes 3}\ket{\widehat T_{\rho=1}}_0=\ket{000}$, i.e., the fully separable product state. Hence $S_2^{(3)}(\widehat T_{\rho=1})=0$, corresponding to the global minimum. Thus one of the two local minima of $\widetilde{\mathcal M}_2$ in~\eqref{eq:weyl_local_minima} corresponds to complete disentanglement.
    \item \emph{Exact cancellation ($\rho=0$, $u=-1$).} At the exact cancellation point~\eqref{eq:weyl_cancellation_state} where magic reaches its global maximum
    \begin{equation}
        \left.
        S_2^{(3)}(\widehat T_\rho)
        \right|_{\rho=0}
        =
        \frac{1}{2}\ln\frac{72}{25}
        \simeq 0.528895.
        \label{eq:weyl_cancellation_multi}
    \end{equation}
    Unlike $\widetilde{\mathcal M}_2$, $S_2^{(3)}$ is not stationary at $u=-1$, instead lying midway up the steep recovery from the product state ($\rho=1$) to the GHZ state ($\rho=-1$).
    \item \emph{GHZ crossing and inflection point ($\rho=-1$, $u=-82/81$).}
At the magic minimum $\rho=-1$, one has
\begin{equation}
    S_2^{(3)}(\widehat T_{\rho=-1})
    =
    \frac{3}{2}\ln 2
    \simeq 1.039721.
    \label{eq:weyl_ghz_multi}
\end{equation}
Indeed, setting $\rho=-1$ in~\eqref{eq:equilateral_weyl_hadamard} yields
$H^{\otimes 3}\ket{\widehat T_{\rho=-1}}_0
=\tfrac{1}{2}\bigl(\ket{000}-\ket{011}-\ket{101}-\ket{110}\bigr)
=\tfrac{1}{\sqrt{2}}\bigl(\ket{+_y +_y +_y}+\ket{-_y -_y -_y}\bigr)$,
where $\ket{\pm_y}=(\ket{0}\pm i\ket{1})/\sqrt{2}$ are the $Y$-eigenstates. Thus $\ket{\widehat T_{\rho=-1}}_0$ is local-unitary equivalent to $\ket{\mathrm{GHZ}}$.
    \item \emph{$W$-state global maximum ($\rho=-3$, $u=-28/27$).} The $\ket{000}$ component of~\eqref{eq:equilateral_weyl_hadamard} vanishes identically, yielding an exact $W$ state up to single-qubit Clifford gates:
    \begin{equation}
        X^{\otimes 3}H^{\otimes 3}\ket{\widehat T_{\rho=-3}}_0
        =
        -\frac{\ket{100}+\ket{010}+\ket{001}}{\sqrt{3}}
        =
        -\ket{W}.
        \label{eq:weyl_W_state}
    \end{equation}
    Here $Z_2^{(3)}=1/9$, so the tripartite multi-entropy attains the universal upper bound for any three-qubit pure state (see Appendix~\ref{app:three_qubit_bound} for a proof),
    \begin{equation}
        \left.
        S_2^{(3)}(\widehat T_\rho)
        \right|_{\rho=-3}
        =
        \ln 3
        \simeq 1.098612.
        \label{eq:weyl_W_multi}
    \end{equation}
    \item \emph{Weyl-cubed limit ($|u|\to\infty$).} As $|\rho|\to\infty$, $l(\rho)\sim 2/\rho$ and
    \begin{equation}
        S_2^{(3)}(\widehat T_\rho)
        =
        \frac{3}{2}\ln 2
        -\frac{16}{\rho^3}
        +\mathcal{O}(\rho^{-4}),
        \label{eq:weyl_asymp_multi}
    \end{equation}
    approaching the pure $W^3$ (GHZ) value $\frac{3}{2}\ln 2$ from below as $u\to+\infty$ and from above as $u\to-\infty$.
\end{itemize}

\subsection{Validity of the derivative expansion}
The pronounced enhancement of magic near $u=-1$, as well as the rapid sweep of tripartite entanglement from complete disentanglement ($S_2^{(3)}=0$ at $u=-80/81$) through the GHZ crossing ($u=-82/81$) to the $W$-state ceiling ($S_2^{(3)}=\ln 3$ at $u=-28/27$), raises the question of whether this interference regime can occur within a controlled higher-derivative expansion. To estimate the required energy scale, we define an effective suppression scale $\Lambda_W$ (for $c_W>0$) via
\begin{equation}
    \frac{c_W}{\Lambda^2}
    =
    \frac{M_{\rm Pl}^2}{\Lambda_W^4},
\end{equation}
which recasts~\eqref{eq:weyl_ratio_equilateral} as
\begin{equation}
    u
    =
    -\frac{5120}{1377}
    \left(\frac{H}{\Lambda_W}\right)^4.
\end{equation}
Exact cancellation ($u=-1$) therefore requires
\begin{equation}
    \Lambda_W
    =
    \left(\frac{5120}{1377}\right)^{1/4}H
    \simeq 1.39\,H,
\end{equation}
which lies outside the regime of a controlled derivative expansion ($\Lambda_W\gg H$).

Nevertheless, the two reflection-symmetric three-point structures are fixed solely by de Sitter symmetry~\cite{Maldacena:2011nz}, independently of the validity of the derivative expansion. Consequently, the helicity state~\eqref{eq:einstein_weyl_state} and its quantum-information measures apply to any linear combination of these two shapes; only the perturbative relation between the mixing parameter $u$ and the action coupling $c_W$ ceases to be controlled near $\Lambda_W\sim H$. Viewed from a quantum-information perspective, magic and tripartite multi-entropy provide complementary probes of gravitational interference: whereas $\widetilde{\mathcal M}_2$ responds symmetrically about $u=-1$ whenever the dominant all-equal-helicity components are suppressed, $S_2^{(3)}$ distinguishes the sign of $1+u$, witnessing complete disentanglement at $\rho=1$ and dynamically accessing the $W$-state maximum $\ln 3$ at $\rho=-3$.

\section{Discussion}
\label{sec:discussion}
We have developed a quantum-information framework for analyzing the helicity structure of tree-level cosmological three-point functions in four-dimensional de Sitter space, mapping the normalized helicity amplitudes of three massless gluons or gravitons to a pure conditional three-qubit state. Deriving closed-form expressions for the phase-invariant stabilizer R\'enyi entropy $\widetilde{\mathcal M}_2$ and the order-two tripartite R\'enyi multi-entropy $S_2^{(3)}$ across all momentum triangles shows that magic and multipartite entanglement extract distinct information from primordial cubic interactions.

Pure Yang-Mills theory and Einstein gravity both satisfy $\ln 2 \le S_2^{(3)} \le \frac{3}{2}\ln 2$ across the momentum simplex and agree in the soft limit ($\widetilde{\mathcal M}_2 = 2\ln(8/7)$, $S_2^{(3)} = \ln 2$), where the state factorizes into a hard Bell pair and a linearly polarized soft qubit. Globally, however, the kinematic landscapes of magic and tripartite entanglement diverge. For example, Yang-Mills magic peaks on the folded edges while $S_2^{(3)}$ peaks at the equilateral centroid, whereas Einstein magic is minimized at the centroid while $S_2^{(3)}$ is minimized in the soft limit.

Adding the parity-even Weyl-cubed ($W^3$) interaction sharpens this separation into a symmetry contrast. Pure $W^3$ prepares a kinematics-independent GHZ state, and in the interfering theory with ratio $u = T_{+++}^{W^3}/T_{+++}^{E}$, flipping the sign of $1+u$ is implemented by the entangling diagonal Clifford operator $-Z_1 Z_2 Z_3 CZ_{12} CZ_{23} CZ_{31}$, which commutes with helicity rephasings. Thus $\widetilde{\mathcal M}_2$ is strictly symmetric about exact cancellation ($u=-1$), whereas $S_2^{(3)}$ is not.

As a result, $S_2^{(3)}$ resolves the two equal-magic minima at $u = -1 \pm 1/81$ into a separable product state ($S_2^{(3)} = 0$) and a state locally equivalent to GHZ ($S_2^{(3)} = \frac{3}{2}\ln 2$). Pushing $u$ further negative drives the state past the GHZ benchmark to a state locally equivalent to $|W\rangle$ at $u = -28/27$, attaining $S_2^{(3)} = \ln 3$. As proved in Appendix~\ref{app:three_qubit_bound}, $\ln 3$ is the sharp upper bound on $S_2^{(3)}$ over all pure three-qubit states, saturated exclusively by the $|W\rangle$ local-unitary class.

These results highlight features specific to cosmology. Unlike Minkowski space, where real massless three-point kinematics are collinear, nondegenerate momentum triangles in $dS_4$ probe cubic vertices directly without an exchanged particle. Moreover, the dominant all-equal-helicity amplitudes near the equilateral triangle possess no total-energy ($E=0$) pole and thus have no direct on-shell flat-space counterpart.

Two caveats govern the physical interpretation of the conditional state. First, although the divergent $\mathcal{O}(\eta_0^{-1})$ Einstein-Hilbert boundary phase cancels identically in the asymptotic overlap, the finite helicity pattern depends on the metric parametrization $h_{ij} = a^2 (e^{\gamma})_{ij}$, since nonlinear field redefinitions can shift contact terms. Second, strong interference near $u=-1$ requires $\Lambda_W \simeq 1.39\,H$, outside a controlled derivative expansion ($\Lambda_W \gg H$), even though de Sitter symmetries guarantee that our exact formulas hold for any linear combination of the two allowed structures.

This framework suggests several natural extensions. On the field-theory side, one can relax parity and de Sitter boost invariance or extend the analysis to higher-point correlators ($n \ge 4$), where particle exchange and gluon--graviton relations enter. On the quantum-information and observational sides, natural directions include genuine multipartite measures, mixed helicity states, connections to continuous-variable diagnostics such as Wigner negativity, and translating these exclusive wavefunction probes into inclusive late-time observables subject to squeezing and decoherence.

Primordial fluctuations are thought to have a quantum origin. Here we have developed a
framework to look at that origin through three qubits, where magic and entanglement can
be read side by side. We look forward to seeing and reporting what lies beyond.

\acknowledgments
Large language models were used in the preparation of this manuscript. Text was drafted subsection by subsection with Gemini Neon, with each subsection revised and refined by the authors through iterative exchanges with the model before proceeding to the next. Calculations were performed with GPT 6.3, cross-checked with Claude Fable 5.2, Opus 5.5 and Gemini Neon, and verified by the authors; numerical figures were generated with Gemini Neon and GPT 6.3, independently checked by the authors in Mathematica. The authors take full responsibility for the accuracy and final content of this work. 

\appendix
\section{A sharp upper bound for pure three-qubit states}
\label{app:three_qubit_bound}

For every normalized pure state of three qubits,
\begin{equation}
  Z_2^{(3)}\geq\frac19,\qquad
  S_2^{(3)}=-\frac12\ln Z_2^{(3)}\leq\ln3 .
  \label{eq:universal_weyl_bound}
\end{equation}
Equality holds precisely for states related to $\ket{W}$ by local
unitaries. Appendix~A of~\cite{Iizuka:2025ioc} establishes the
maximum within the $W$ class. The argument below permits arbitrary
complex amplitudes and covers the full pure-state space.

\paragraph{Schmidt decomposition.}
Across $C\mid AB$, write
\begin{equation}
  \ket{\psi}
     =\sqrt p\,\ket{U}_{AB}\ket{0}_C
       +\sqrt q\,\ket{V}_{AB}\ket{1}_C,\qquad
  p+q=1,\quad p\geq q,\quad z=p-q .
\end{equation}
Identify each two-qubit ket with its $2\times2$ coefficient matrix.
Local unitaries on $A$ and $B$ put $U$ into Schmidt form. Orthogonality
then fixes the diagonal of $V$ up to one complex parameter,
\begin{equation}
 U=\begin{pmatrix}a&0\\0&b\end{pmatrix},\qquad
 V=\begin{pmatrix}b h&v\\w&-a h\end{pmatrix},\qquad
 a\geq b\geq0,\quad a^2+b^2=|h|^2+|v|^2+|w|^2=1 .
\end{equation}
For $q=0$ we may choose any normalized $V$ orthogonal to $U$. Define
\begin{equation}
 r=a^2-b^2,\quad t^2=1-4|\det V|^2,\quad
 \gamma=r^2|h|^2,\quad \eta=r(|v|^2-|w|^2).
\end{equation}
Here $r,t\in[0,1]$ are the respective single-qubit Bloch lengths
of the two Schmidt vectors, and $0\leq\gamma\leq r^2$.

\paragraph{Four-copy identity.}
Let $U_0=U$, $U_1=V$, $p_0=p$, $p_1=q$, and set
$F(A,B,C,D)=\operatorname{Tr}(AB^\dagger CD^\dagger)$.
Tracing out $C$ gives $\rho_{AB}=\sum_i p_i\ket{U_i}\bra{U_i}$.
Regroup the matrix elements as
$\mathcal R_{aa',bb'}=(\rho_{AB})_{ab,a'b'}$.
In this arrangement the four swap contractions close into a trace,
\begin{equation}
 \mathcal R=\sum_i p_i U_i\otimes\overline{U_i},\qquad
 Z_2^{(3)}=\operatorname{Tr}\big[(\mathcal R\mathcal R^\dagger)^2\big].
\end{equation}
The bar denotes entrywise conjugation. Expanding the product and
taking the trace on each tensor factor yields
\begin{equation}
 Z_2^{(3)}
 =\sum_{i,j,k,l=0}^1 p_i p_j p_k p_l\,|F(U_i,U_j,U_k,U_l)|^2 .
 \label{eq:weyl_schmidt_trace}
\end{equation}
Direct multiplication gives the seven groups of terms below. Each row
collects the arguments related by a two-step cyclic shift or by
Hermitian conjugation of the trace.
\[
\begin{array}{c|c|c}
 (A,B,C,D)&\text{Multiplicity}&4|F(A,B,C,D)|^2\\ \hline
 (U,U,U,U)&1&(1+r^2)^2\\
 (V,V,V,V)&1&(1+t^2)^2\\
 (U,U,U,V)&4&(1-r^2)\gamma\\
 (V,V,V,U)&4&(1-t^2)\gamma\\
 (U,V,U,V)&2&(1-r^2)(1-t^2)\\
 (U,U,V,V)&2&(1-\gamma+\eta)^2\\
 (U,V,V,U)&2&(1-\gamma-\eta)^2
\end{array}
\]
For example, $\operatorname{Tr}(UV^\dagger)=0$ implies
$\operatorname{Tr}[(UV^\dagger)^2]=-2\det(UV^\dagger)$,
which gives the fifth row. For the third and fourth rows, use
$MM^\dagger M=M-(\det M)\operatorname{adj}(M^\dagger)$ for a
$2\times2$ matrix with $\operatorname{Tr}(MM^\dagger)=1$, and the
orthogonality of $U$ and $V$. The last two rows follow by taking
the overlaps of the reductions on $A$ and $B$, respectively.

\paragraph{Minimization.}
Put $d=q^2t^2-p^2r^2$ and $L=p^2r^2+q^2t^2-2pq\gamma$.
Summing the seven contributions in \eqref{eq:weyl_schmidt_trace} gives
\begin{equation}
\begin{aligned}
 4Z_2^{(3)}={}&p^4(1+r^2)^2+q^4(1+t^2)^2
            +4pq\gamma\big[p^2(1-r^2)+q^2(1-t^2)\big]\\
 &+2p^2q^2\big[(1-r^2)(1-t^2)+2(1-\gamma)^2+2\eta^2\big].
\end{aligned}
\end{equation}
Using $p+q=1$ and $p^2-q^2=z$, this simplifies to
\begin{equation}
  8 Z_2^{(3)}
  =1+z^4-4zd+2L^2+8p^2q^2\eta^2+8pq z^2\gamma .
  \label{eq:weyl_sum_squares}
\end{equation}
When $d\leq0$, every contribution after the constant is nonnegative,
so $Z_2^{(3)}\geq1/8$. When $d>0$, we have
\begin{equation}
 L-d=2p(pr^2-q\gamma)\geq0,
 \qquad 0\leq zd\leq zq^2=\frac{z(1-z)^2}{4}\leq\frac1{27}.
\end{equation}
The function $z(1-z)^2/4$ attains its maximum at $z=1/3$. Applying the
arithmetic--geometric mean inequality to $z^4,d^2,d^2$ gives
\begin{equation}
 8 Z_2^{(3)}\geq1-4zd+z^4+2d^2
       \geq 1-4zd+3(zd)^{4/3}\geq\frac89,
\end{equation}
because $1-4x+3x^{4/3}$ decreases on $[0,1/27]$.
This proves \eqref{eq:universal_weyl_bound}.

\paragraph{Equality.}
Saturation requires $z=1/3$, $p=2/3$, $q=1/3$, and $d=q^2$.
The latter condition forces $r=0$ and $t=1$. Hence $\ket{U}$ is
maximally entangled and $\ket{V}$ is a product state. Local unitaries
can take $\ket{V}$ to $\ket{00}$. Orthogonality and maximal
entanglement then force $\ket{U}$ to be an equal-weight superposition
of $\ket{01}$ and $\ket{10}$. Removing the phases by local rotations
gives
\begin{equation}
 \ket{\psi}\ \sim_{\mathrm{LU}}\
 \sqrt{\frac23}\frac{\ket{01}+\ket{10}}{\sqrt2}\ket{0}
     +\frac1{\sqrt3}\ket{00}\ket{1}=\ket{W}.
\end{equation}
Conversely, these parameters give $Z_2^{(3)}=1/9$.


\begin{thebibliography}{999}

\bibitem{Mukhanov:1981xt}
V.~F.~Mukhanov and G.~V.~Chibisov,
``Quantum Fluctuations and a Nonsingular Universe,''
JETP Lett. \textbf{33}, 532--535 (1981).

\bibitem{Starobinsky:1979ty}
A.~A.~Starobinsky,
``Spectrum of relict gravitational radiation and the early state of the universe,''
JETP Lett. \textbf{30}, 682--685 (1979).

\bibitem{Martin:2019wta}
J.~Martin,
``Cosmic Inflation, Quantum Information and the Pioneering Role of John S Bell in Cosmology,''
Universe \textbf{5}, no.4, 92 (2019)
[arXiv:1904.00083 [quant-ph]].

\bibitem{Grishchuk:1990bj}
L.~P.~Grishchuk and Y.~V.~Sidorov,
``Squeezed quantum states of relic gravitons and primordial density fluctuations,''
Phys. Rev. D \textbf{42}, 3413--3421 (1990).

\bibitem{Albrecht:1992kf}
A.~Albrecht, P.~Ferreira, M.~Joyce and T.~Prokopec,
``Inflation and squeezed quantum states,''
Phys. Rev. D \textbf{50}, 4807--4820 (1994)
[arXiv:astro-ph/9303001 [astro-ph]].

\bibitem{Polarski:1995jg}
D.~Polarski and A.~A.~Starobinsky,
``Semiclassicality and decoherence of cosmological perturbations,''
Class. Quant. Grav. \textbf{13}, 377--392 (1996)
[arXiv:gr-qc/9504030 [gr-qc]].

\bibitem{Kiefer:1998qe}
C.~Kiefer, D.~Polarski and A.~A.~Starobinsky,
``Quantum to classical transition for fluctuations in the early universe,''
Int. J. Mod. Phys. D \textbf{7}, 455--462 (1998)
[arXiv:gr-qc/9802003 [gr-qc]].

\bibitem{Burgess:2014eoa}
C.~P.~Burgess, R.~Holman, G.~Tasinato and M.~Williams,
``EFT Beyond the Horizon: Stochastic Inflation and How Primordial Quantum Fluctuations Go Classical,''
JHEP \textbf{03}, 090 (2015)
[arXiv:1408.5002 [hep-th]].

\bibitem{Nelson:2016kjm}
E.~Nelson,
``Quantum Decoherence During Inflation from Gravitational Nonlinearities,''
JCAP \textbf{03}, 022 (2016)
[arXiv:1601.03734 [gr-qc]].

\bibitem{Burgess:2022nwu}
C.~P.~Burgess, R.~Holman, G.~Kaplanek, J.~Martin and V.~Vennin,
``Minimal decoherence from inflation,''
JCAP \textbf{07}, 022 (2023)
[arXiv:2211.11046 [hep-th]].

\bibitem{Maldacena:2012xp}
J.~Maldacena and G.~L.~Pimentel,
``Entanglement entropy in de Sitter space,''
JHEP \textbf{02}, 038 (2013)
[arXiv:1210.7244 [hep-th]].

\bibitem{Martin:2015qta}
J.~Martin and V.~Vennin,
``Quantum Discord of Cosmic Inflation: Can we Show that CMB Anisotropies are of Quantum-Mechanical Origin?''
Phys. Rev. D \textbf{93}, no.2, 023505 (2016)
[arXiv:1510.04038 [astro-ph.CO]].

\bibitem{Brahma:2020zpk}
S.~Brahma, O.~Alaryani and R.~Brandenberger,
``Entanglement entropy of cosmological perturbations,''
Phys. Rev. D \textbf{102}, no.4, 043529 (2020)
[arXiv:2005.09688 [hep-th]].

\bibitem{Campo:2005sv}
D.~Campo and R.~Parentani,
``Inflationary spectra and violations of Bell inequalities,''
Phys. Rev. D \textbf{74}, 025001 (2006)
[arXiv:astro-ph/0505376 [astro-ph]].

\bibitem{Maldacena:2015bha}
J.~Maldacena,
``A model with cosmological Bell inequalities,''
Fortsch. Phys. \textbf{64}, 10--23 (2016)
[arXiv:1508.01082 [hep-th]].

\bibitem{Martin:2017zxs}
J.~Martin and V.~Vennin,
``Obstructions to Bell CMB Experiments,''
Phys. Rev. D \textbf{96}, no.6, 063501 (2017)
[arXiv:1706.05001 [astro-ph.CO]].

\bibitem{Green:2020whw}
D.~Green and R.~A.~Porto,
``Signals of a Quantum Universe,''
Phys. Rev. Lett. \textbf{124}, no.25, 251302 (2020)
[arXiv:2001.09149 [hep-th]].

\bibitem{Haque:2025pav}
S.~S.~Haque, G.~Jafari and B.~Underwood,
``Inflation is Not Magic,''
[arXiv:2512.10126 [hep-th]].

\bibitem{Ireland:2026txt}
A.~Ireland and V.~Vennin,
``When inflationary perturbations refuse to classicalise: the role of non-Gaussianity in Wigner negativity,''
JCAP \textbf{07}, 042 (2026)
[arXiv:2601.22219 [gr-qc]].

\bibitem{Tejerina-Perez:2026yrq}
P.~Tejerina-P{\'e}rez, D.~Bertacca, R.~Jimenez and L.~Sarieddine,
``A Bell experiment in an entangled Universe,''
JCAP \textbf{07}, 030 (2026)
[arXiv:2603.25879 [astro-ph.CO]].

\bibitem{Tejerina-Perez:2026iaw}
P.~Tejerina-P{\'e}rez, L.~Sarieddine, D.~Bertacca and R.~Jimenez,
``A Bell experiment during inflation: probing quantum entanglement in tensor fluctuations through correlations of primordial scalar curvature perturbations,''
JCAP \textbf{07}, 031 (2026)
[arXiv:2603.25881 [astro-ph.CO]].

\bibitem{Soda:2026gyh}
J.~Soda,
``Primordial Graviton Entanglement in Quasicrystalline Inflation,''
[arXiv:2610.15249 [gr-qc]].

\bibitem{Arkani-Hamed:2018kmz}
N.~Arkani-Hamed, D.~Baumann, H.~Lee and G.~L.~Pimentel,
``The Cosmological Bootstrap: Inflationary Correlators from Symmetries and Singularities,''
JHEP \textbf{04}, 105 (2020)
[arXiv:1811.00024 [hep-th]].

\bibitem{Baumann:2022jpr}
D.~Baumann, D.~Green, A.~Joyce, E.~Pajer, G.~L.~Pimentel, C.~Sleight and M.~Taronna,
``Snowmass White Paper: The Cosmological Bootstrap,''
SciPost Phys. Comm. Rep. \textbf{2024}, 1 (2024)
[arXiv:2203.08121 [hep-th]].

\bibitem{Albayrak:2026auu}
S.~Albayrak and S.~Kharel,
``Cosmological Correlators from Scattering Amplitudes: A Review,''
[arXiv:2609.19252 [hep-th]].

\bibitem{Albayrak:2018tam}
S.~Albayrak and S.~Kharel,
``Towards the higher point holographic momentum space amplitudes,''
JHEP \textbf{02}, 040 (2019)
[arXiv:1810.12459 [hep-th]].

\bibitem{Albayrak:2019yve}
S.~Albayrak and S.~Kharel,
``Towards the higher point holographic momentum space amplitudes. Part II. Gravitons,''
JHEP \textbf{12}, 135 (2019)
[arXiv:1908.01835 [hep-th]].

\bibitem{Albayrak:2023kfk}
S.~Albayrak, S.~Kharel and X.~Wang,
``Momentum-space formulae for AdS correlators for diverse theories in diverse dimensions,''
JHEP \textbf{07}, 281 (2024)
[arXiv:2312.02154 [hep-th]].

\bibitem{Bonifacio:2022vwa}
J.~Bonifacio, H.~Goodhew, A.~Joyce, E.~Pajer and D.~Stefanyszyn,
``The graviton four-point function in de Sitter space,''
JHEP \textbf{06}, 212 (2023)
[arXiv:2212.07370 [hep-th]].

\bibitem{Armstrong:2023phb}
C.~Armstrong, H.~Goodhew, A.~Lipstein and J.~Mei,
``Graviton trispectrum from gluons,''
JHEP \textbf{08}, 206 (2023)
[arXiv:2304.07206 [hep-th]].

\bibitem{Seki:2014cgq}
S.~Seki, I.~Y.~Park and S.~J.~Sin,
``Variation of Entanglement Entropy in Scattering Process,''
Phys. Lett. B \textbf{743}, 147--153 (2015)
[arXiv:1412.7894 [hep-th]].

\bibitem{Peschanski:2016hgk}
R.~Peschanski and S.~Seki,
``Entanglement Entropy of Scattering Particles,''
Phys. Lett. B \textbf{758}, 89--92 (2016)
[arXiv:1602.00720 [hep-th]].

\bibitem{Grignani:2016igg}
G.~Grignani and G.~W.~Semenoff,
``Scattering and momentum space entanglement,''
Phys. Lett. B \textbf{772}, 699--703 (2017)
[arXiv:1612.08858 [hep-th]].

\bibitem{Cervera-Lierta:2017tdt}
A.~Cervera-Lierta, J.~I.~Latorre, J.~Rojo and L.~Rottoli,
``Maximal Entanglement in High Energy Physics,''
SciPost Phys. \textbf{3}, 036 (2017)
[arXiv:1703.02989 [hep-th]].

\bibitem{Beane:2018oxh}
S.~R.~Beane, D.~B.~Kaplan, N.~Klco and M.~J.~Savage,
``Entanglement Suppression and Emergent Symmetries of Strong Interactions,''
Phys. Rev. Lett. \textbf{122}, no.10, 102001 (2019)
[arXiv:1812.03138 [nucl-th]].

\bibitem{Cheung:2020uts}
C.~Cheung and G.~N.~Remmen,
``Entanglement and the Double Copy,''
[arXiv:2002.10470 [hep-th]].

\bibitem{Afik:2020onf}
Y.~Afik and J.~R.~M.~de Nova,
``Entanglement and quantum tomography with top quarks at the LHC,''
Eur. Phys. J. Plus \textbf{136}, no.9, 907 (2021)
[arXiv:2003.02280 [quant-ph]].

\bibitem{Fabbrichesi:2021npl}
M.~Fabbrichesi, R.~Floreanini and G.~Panizzo,
``Testing Bell Inequalities at the LHC with Top-Quark Pairs,''
Phys. Rev. Lett. \textbf{127}, no.16, 161801 (2021)
[arXiv:2102.11883 [hep-ph]].

\bibitem{Low:2021ufv}
I.~Low and T.~Mehen,
``Symmetry from entanglement suppression,''
Phys. Rev. D \textbf{104}, no.7, 074014 (2021)
[arXiv:2104.10835 [hep-th]].

\bibitem{Beane:2021zvo}
S.~R.~Beane, R.~C.~Farrell and M.~Varma,
``Entanglement minimization in hadronic scattering with pions,''
Int. J. Mod. Phys. A \textbf{36}, no.30, 2150205 (2021)
[arXiv:2108.00646 [hep-ph]].

\bibitem{Severi:2021cnj}
C.~Severi, C.~D.~E.~Boschi, F.~Maltoni and M.~Sioli,
``Quantum tops at the LHC: from entanglement to Bell inequalities,''
Eur. Phys. J. C \textbf{82}, no.4, 285 (2022)
[arXiv:2110.10112 [hep-ph]].

\bibitem{Fonseca:2021uhy}
J.~D.~Fonseca, B.~Hiller, J.~B.~Araujo, I.~G.~da Paz and M.~Sampaio,
``Entanglement and scattering in quantum electrodynamics: S-matrix information from an entangled spectator particle,''
Phys. Rev. D \textbf{106}, no.5, 056015 (2022)
[arXiv:2112.01300 [quant-ph]].

\bibitem{Fan:2021qxa}
J.~Fan, G.~M.~Deng and X.~J.~Ren,
``Entanglement entropy and monotones in scattering process,''
Phys. Rev. D \textbf{104}, no.11, 116021 (2021)
[arXiv:2112.04254 [hep-th]].

\bibitem{Aoude:2022imd}
R.~Aoude, E.~Madge, F.~Maltoni and L.~Mantani,
``Quantum SMEFT tomography: Top quark pair production at the LHC,''
Phys. Rev. D \textbf{106}, no.5, 055007 (2022)
[arXiv:2203.05619 [hep-ph]].

\bibitem{Fedida:2022izl}
S.~Fedida and A.~Serafini,
``Tree-level entanglement in quantum electrodynamics,''
Phys. Rev. D \textbf{107}, no.11, 116007 (2023)
[arXiv:2209.01405 [quant-ph]].

\bibitem{Liu:2022grf}
Q.~Liu, I.~Low and T.~Mehen,
``Minimal entanglement and emergent symmetries in low-energy QCD,''
Phys. Rev. C \textbf{107}, no.2, 025204 (2023)
[arXiv:2210.12085 [quant-ph]].

\bibitem{Shivashankara:2023koj}
S.~Shivashankara,
``Entanglement Entropy of Compton Scattering with a Witness,''
Can. J. Phys. \textbf{101}, 757--766 (2023)
[arXiv:2305.10027 [hep-th]].

\bibitem{Miller:2023ujx}
G.~A.~Miller,
``Entanglement Maximization in Low-Energy Neutron-Proton Scattering,''
[arXiv:2306.03239 [nucl-th]].

\bibitem{Miller:2023snw}
G.~A.~Miller,
``The Entanglement of Elastic and Inelastic Scattering,''
[arXiv:2306.14800 [nucl-th]].

\bibitem{Morales:2023gow}
R.~A.~Morales,
``Exploring Bell inequalities and quantum entanglement in vector boson scattering,''
[arXiv:2306.17247 [hep-ph]].

\bibitem{Carena:2023vjc}
M.~Carena, I.~Low, C.~E.~M.~Wagner and M.~L.~Xiao,
``Entanglement suppression, enhanced symmetry, and a standard-model-like Higgs boson,''
Phys. Rev. D \textbf{109}, no.5, L051901 (2024)
[arXiv:2307.08112 [hep-ph]].

\bibitem{ATLAS:2023fsd}
G.~Aad \textit{et al.} [ATLAS],
``Observation of quantum entanglement with top quarks at the ATLAS detector,''
Nature \textbf{633}, no.8030, 542--547 (2024)
[arXiv:2311.07288 [hep-ex]].

\bibitem{Blasone:2024dud}
M.~Blasone, G.~Lambiase and B.~Micciola,
``Entanglement distribution in Bhabha scattering with entangled spectator particle,''
[arXiv:2401.10715 [quant-ph]].

\bibitem{Barr:2024djo}
A.~J.~Barr, M.~Fabbrichesi, R.~Floreanini, E.~Gabrielli and L.~Marzola,
``Quantum entanglement and Bell inequality violation at colliders,''
Prog. Part. Nucl. Phys. \textbf{139}, 104134 (2024)
[arXiv:2402.07972 [hep-ph]].

\bibitem{Aoude:2024xpx}
R.~Aoude, G.~Elor, G.~N.~Remmen and O.~Sumensari,
``Positivity in Amplitudes and Quantum Entanglement,''
Fortsch. Phys. \textbf{74}, no.5, e70113 (2026)
[arXiv:2402.16956 [hep-th]].

\bibitem{Duch:2024pep}
M.~Duch, A.~Strumia and A.~Titov,
``New physics in spin entanglement,''
[arXiv:2403.14757 [hep-ph]].

\bibitem{Hu:2024hex}
T.~R.~Hu, S.~Chen and F.~K.~Guo,
``Entanglement suppression and low-energy scattering of heavy mesons,''
[arXiv:2404.05958 [hep-ph]].

\bibitem{Kowalska:2024kbs}
K.~Kowalska and E.~M.~Sessolo,
``Entanglement in flavored scalar scattering,''
JHEP \textbf{07}, 156 (2024)
[arXiv:2404.13743 [hep-ph]].

\bibitem{Low:2024mrk}
I.~Low and Z.~Yin,
``Area law for entanglement entropy in particle scattering,''
Phys. Rev. D \textbf{113}, no.6, 065004 (2026)
[arXiv:2405.08056 [hep-th]].

\bibitem{CMS:2024pts}
A.~Hayrapetyan \textit{et al.} [CMS],
``Observation of quantum entanglement in top quark pair production in proton-proton collisions at $\sqrt{s} = 13$ TeV,''
Rept. Prog. Phys. \textbf{87}, no.11, 117801 (2024)
[arXiv:2406.03976 [hep-ex]].

\bibitem{Chang:2024wrx}
S.~Chang and G.~Jacobo,
``Consequences of Minimal Entanglement in Bosonic Field Theories,''
[arXiv:2409.13030 [hep-ph]].

\bibitem{Low:2024hvn}
I.~Low and Z.~Yin,
``Entanglement Entropy is Elastic Cross Section,''
[arXiv:2410.22414 [hep-th]].

\bibitem{Hu:2025bds}
T.~R.~Hu, K.~Sone, F.~K.~Guo, T.~Hyodo and I.~Low,
``Entanglement Suppression, Quantum Statistics and Symmetries in Spin-3/2 Baryon Scatterings,''
Phys. Rev. Research \textbf{7}, 043306 (2025)
[arXiv:2506.08960 [hep-ph]].

\bibitem{Sou:2025efh}
C.~M.~Sou, Y.~Wang and X.~Zhang,
``Entanglement features in scattering mediated by heavy particles,''
JHEP \textbf{10}, 003 (2025)
[arXiv:2507.03555 [hep-th]].

\bibitem{Fan:2025eep}
J.~Fan, X.~Ji and X.~J.~Ren,
``Entanglement entropy of particles in a perturbative scattering,''
[arXiv:2508.12612 [hep-th]].

\bibitem{Kowalska:2025qef}
K.~Kowalska and E.~M.~Sessolo,
``Qubit entanglement from forward scattering,''
[arXiv:2510.04200 [hep-ph]].

\bibitem{Gu:2025ijz}
J.~Gu, S.~J.~Lin, D.~Y.~Shao, L.~T.~Wang and S.~X.~Yang,
``Decoherence in high energy collisions as renormalization group flow,''
[arXiv:2510.13951 [hep-ph]].

\bibitem{Nunez:2025xds}
C.~N{\'u}{\~n}ez, M.~Pardina, M.~Asorey, J.~I.~Latorre and A.~Cervera-Lierta,
``Gauge and diffeomorphism invariance from quantum information principles,''
Phys. Rev. D \textbf{113}, no.9, 096019 (2026)
[arXiv:2511.04358 [hep-th]].

\bibitem{Lyu:2025eym}
K.~F.~Lyu, R.~Muraleedharan and K.~Sinha,
``Entanglement, Yang-Mills, and the Scattering Matrix as an SU(N)-equivariant Kernel,''
JHEP \textbf{06}, 210 (2026)
[arXiv:2511.09623 [hep-ph]].

\bibitem{Peschanski:2026eei}
R.~Peschanski and S.~Seki,
``Entanglement in Elastic and Inelastic Two-particle Scatterings at High Energy,''
[arXiv:2601.22502 [hep-th]].

\bibitem{Afik:2026pxv}
Y.~Afik, R.~Demina, A.~Herrera, O.~Hindrichs,
J.~R.~Mu{\~n}oz de Nova and B.~Ravina,
``Experimental characterization of the hierarchy of quantum correlations in top quark pairs,''
Phys. Rev. D \textbf{113}, no.9, 096015 (2026)
[arXiv:2602.15115 [quant-ph]].

\bibitem{Blasone:2026ced}
M.~Blasone, S.~De Siena, G.~Lambiase, B.~Micciola and K.~Simonov,
``Characterizing entanglement dynamics in QED scattering processes,''
[arXiv:2604.10136 [quant-ph]].

\bibitem{Low:2026evp}
I.~Low, T.~R.~Richardson and S.~Trifinopoulos,
``Quantum Resources and Wigner Symmetry in Nucleon-Nucleon Scattering from Effective Field Theory,''
[arXiv:2606.17148 [nucl-th]].

\bibitem{Banacki:2026rzl}
M.~Banacki, M.~Ohta, A.~S.~Shaleena, P.~Caban, M.~Eckstein, K.~Sakurai, M.~Spannowsky and P.~Horodecki,
``Qubit-qubit-qutrit quantum correlations in H{\textrightarrow}ff{\textasciimacron}V,''
Phys. Rev. D \textbf{114}, no.9, 093007 (2026)
doi:10.1103/hv6p-c34d
[arXiv:2607.26122 [hep-ph]].

\bibitem{Cao:2026zqo}
H.~Cao, Y.~Guo, Y.~Hatta and J.~Schoenleber,
``Three-qubit entanglement in the Bethe-Heitler process,''
[arXiv:2608.18030 [quant-ph]].

\bibitem{Yamagishi:2026gte}
J.~Yamagishi,
``Genuine Tripartite Entanglement Selects Gauge-Invariant Theories,''
[arXiv:2608.18732 [hep-ph]].

\bibitem{Beane:2026gkh}
S.~R.~Beane and R.~C.~Farrell,
``Local universality of non-local quantum resources in rotationally invariant scattering,''
[arXiv:2610.06791 [quant-ph]].

\bibitem{Zheng:2026see}
Y.~H.~Zheng and J.~Gu,
``Scattering entanglement entropy between one particle species and the others,''
[arXiv:2610.10704 [hep-th]].

\bibitem{Grieninger:2026fcr}
S.~Grieninger,
``Electric Flux as a Criterion for String Breaking and Schwinger Pair Production,''
[arXiv:2610.24175 [hep-ph]].

\bibitem{Subba:2026rst}
A.~Subba and Y.~Shi,
``Non-Classicality in $tW$ system via negativity and geometric quantum discord,''
[arXiv:2610.27404 [hep-ph]].

\bibitem{Fucilla:2026oal}
M.~Fucilla,
``Spin entanglement in $pp$ and $pA$ collisions: high-energy TMD effects and fragmentation probes,''
[arXiv:2611.11568 [hep-ph]].


\bibitem{Chatterjee:2026pub}
S.~Chatterjee, K.~Kowalska and E.~M.~Sessolo,
``Perturbative unitarity bounds from qubit entanglement in scalar scattering and QED,''
[arXiv:2611.32842 [hep-ph]].

\bibitem{Cao:2026zsa}
H.~Cao and F.~Petriello,
``Enhanced tripartite entanglement near radiation zeroes,''
[arXiv:2611.37717 [hep-ph]].

\bibitem{Aoude:2026wes}
R.~Aoude, N.~Moynihan and M.~Reichenberg Ashby,
``Witnessing entanglement with the S-Matrix,''
[arXiv:2612.24902 [hep-th]].

\bibitem{Bravyi:2004isx}
S.~Bravyi and A.~Kitaev,
``Universal quantum computation with ideal Clifford gates and noisy ancillas,''
Phys. Rev. A \textbf{71}, no.2, 022316 (2005)
[arXiv:quant-ph/0403025 [quant-ph]].

\bibitem{Leone:2021rzd}
L.~Leone, S.~F.~E.~Oliviero and A.~Hamma,
``Stabilizer R{\'e}nyi Entropy,''
Phys. Rev. Lett. \textbf{128}, no.5, 050402 (2022)
[arXiv:2106.12587 [quant-ph]].

\bibitem{Robin:2024oqc}
C.~E.~P.~Robin and M.~J.~Savage,
``Quantum complexity fluctuations from nuclear and hypernuclear forces,''
Phys. Rev. C \textbf{112}, no.4, 044004 (2025)
[arXiv:2405.10268 [nucl-th]].

\bibitem{White:2024nuc}
C.~D.~White and M.~J.~White,
``Magic states of top quarks,''
Phys. Rev. D \textbf{110}, no.11, 116016 (2024)
[arXiv:2406.07321 [hep-ph]].

\bibitem{Liu:2025qfl}
Q.~Liu, I.~Low and Z.~Yin,
``Quantum magic in quantum electrodynamics,''
Phys. Rev. D \textbf{113}, no.5, 056001 (2026)
[arXiv:2503.03098 [quant-ph]].

\bibitem{Aoude:2025jzc}
R.~Aoude, H.~Banks, C.~D.~White and M.~J.~White,
``Probing new physics in the top sector using quantum information,''
Phys. Rev. D \textbf{113}, no.11, 115066 (2026)
[arXiv:2505.12522 [hep-ph]].

\bibitem{Busoni:2025dns}
G.~Busoni, J.~Gargalionis, E.~N.~V.~Wallace and M.~J.~White,
``Emergent symmetry in a two-Higgs-doublet model from quantum information and nonstabilizerness,''
Phys. Rev. D \textbf{112}, no.3, 035022 (2025)
[arXiv:2506.01314 [hep-ph]].

\bibitem{Gargalionis:2025iqs}
J.~Gargalionis, N.~Moynihan, S.~Trifinopoulos, E.~N.~V.~Wallace,
C.~D.~White and M.~J.~White,
``Spin versus nonstabilizerness in gluon and graviton scattering,''
Phys. Rev. D \textbf{113}, no.1, 016007 (2026)
[arXiv:2508.14967 [hep-th]].

\bibitem{Liu:2025bgw}
Q.~Liu, I.~Low and Z.~Yin,
``A Quantum Computational Determination of the Weak Mixing Angle in the Standard Model,''
[arXiv:2509.18251 [hep-ph]].

\bibitem{Durupt:2025wuk}
V.~Durupt, F.~Maltoni and O.~Mattelaer,
``Automated computation of spin-density matrices and quantum observables for collider physics,''
JHEP \textbf{04}, 103 (2026)
[arXiv:2510.17730 [hep-ph]].

\bibitem{Robin:2025dgw}
C.~E.~P.~Robin and M.~J.~Savage,
``Antiflatness and nonlocal nonstabilizerness in two-particle scattering processes,''
Phys. Rev. D \textbf{114}, no.1, 014007 (2026)
[arXiv:2510.23426 [quant-ph]].

\bibitem{Cheng:2025zaw}
K.~Cheng, T.~Han and S.~Trifinopoulos,
``Quantum information at the electron-ion collider,''
Phys. Rev. D \textbf{114}, no.5, L051301 (2026)
[arXiv:2510.23773 [hep-ph]].

\bibitem{CMS:2025cim}
CMS Collaboration,
``Observation of magic states of top quark pairs produced in proton-proton collisions at $\sqrt{s}=13~\mathrm{TeV}$,''
CMS-PAS-TOP-25-001 (2025).

\bibitem{Guo:2026yhz}
Y.~C.~Guo, T.~Han, M.~Low and Y.~Su,
``Quantum tomography of fermion pairs in $e^+e^-$ collisions: Longitudinal beam polarization effects,''
Phys. Rev. D \textbf{114}, no.11, 113001 (2026)
[arXiv:2602.02719 [hep-ph]].

\bibitem{Antozzi:2026vdi}
L.~Antozzi, E.~Chalbaud, F.~D{\'e}liot, F.~Fabbri, M.~C.~N.~Fiolhais,
B.~Fuks, A.~Onofre, M.~White and P.~Zhu,
``Extracting a toponium signal at the LHC with spin and quantum information tools,''
JHEP \textbf{06}, 139 (2026)
[arXiv:2602.23426 [hep-ph]].

\bibitem{Gargalionis:2026onv}
J.~Gargalionis, N.~Moynihan, M.~L.~Reichenberg Ashby,
E.~N.~V.~Wallace, C.~D.~White and M.~J.~White,
``Non-local nonstabiliserness in Gluon and Graviton Scattering,''
[arXiv:2603.04148 [hep-th]].

\bibitem{Busoni:2026lvp}
G.~Busoni, J.~Gargalionis, E.~N.~V.~Wallace and M.~J.~White,
``Analytic formulas for nonlocal nonstabilizerness in bipartite systems of qutrits and ququints,''
Phys. Rev. A \textbf{114}, no.4, 042414 (2026)
[arXiv:2603.09155 [quant-ph]].

\bibitem{Cao:2026aye}
Q.~H.~Cao, Y.~Liu, H.~Qi, H.~Zhang and H.~Zhao,
``Symmetry Breaking as Quantum Gate: Entropy and Weak Mixing Angle,''
[arXiv:2605.22070 [hep-ph]].

\bibitem{Cheng:2026ktp}
K.~Cheng, T.~Han, G.~Li and B.~Yan,
``Quantum Information of Photon Pairs at Lepton Colliders,''
[arXiv:2606.30759 [hep-ph]].

\bibitem{Li:2026udy}
C.~Li, T.~Ma and M.~Zhu,
``Local Minimum of Spin-Sector Magic at the CP-Conserving Point in Low-Energy Neutron-Proton Scattering,''
[arXiv:2606.31501 [hep-ph]].

\bibitem{Alvarado:2026owd}
C.~Alvarado, A.~Aranda, C.~Bonilla, Y.~Lua and E.~Rodr{\'\i}guez-Mart{\'\i}nez,
``Production of Magic States via $Z$ Bosons and Dark Photons,''
[arXiv:2607.00229 [hep-ph]].

\bibitem{deLima:2026jbb}
C.~H.~de Lima, N.~McGinnis and D.~McKeen,
``High energy photon polarimetry at lepton colliders: Quantum information from converted photons,''
Phys. Rev. D \textbf{114}, no.9, 096028 (2026)
[arXiv:2607.08816 [hep-ph]].

\bibitem{Chu:2026yxm}
J.~Chu and S.~Kharel,
``Magic without a phase: phase-independent stabilizer R{\'e}nyi entropy in gluon scattering,''
[arXiv:2607.13134 [hep-th]].

\bibitem{Li:2026zum}
Y.~Y.~Li, I.~Low, Y.~L.~Wang and Z.~Yin,
``Quantum Magic in High Energy Collision,''
[arXiv:2608.19095 [hep-ph]].

\bibitem{Chang:2026nzq}
S.~Chang, T.~Driscoll and S.~Trifinopoulos,
``Next-to-Leading-Order Electroweak Corrections to Quantum Observables in Lepton-Lepton Collisions,''
[arXiv:2608.27559 [hep-ph]].

\bibitem{Kadam:2026srm}
S.~V.~Kadam, A.~Bjel{\v{c}}i{\'c}, N.~Schunck and K.~Wendt,
``Quantum Complexity in Nuclear Scattering and Fission Dynamics,''
[arXiv:2609.03240 [quant-ph]].

\bibitem{Liu:2026gju}
Q.~Liu, I.~Low and Z.~Yin,
``Quantum Magic and the Strong Coupling Constant,''
[arXiv:2610.11121 [hep-ph]].

\bibitem{Chu:2026euw}
J.~Chu and S.~Kharel,
``Stabilizer R{\'e}nyi Entropy Without a Phase Reference,''
[arXiv:2610.18955 [quant-ph]].

\bibitem{White:2026jjv}
C.~D.~White,
``The quantum magic of top quarks,''
[arXiv:2611.03211 [hep-ph]].

\bibitem{Keeble:2026fdx}
J.~W.~T.~Keeble, C.~E.~P.~Robin, F.~Rocco and M.~J.~Savage,
``Features of Non-Local Quantum Correlations in Nuclei,''
[arXiv:2611.08776 [nucl-th]].

\bibitem{Shen:2026lsn}
Z.~H.~Shen, Z.~Yin and H.~L.~Zhang,
``Magic Is in the Eye of the Measure,''
[arXiv:2611.08586 [quant-ph]].

\bibitem{Chen:2026uve}
J.~W.~Chen and Y.~H.~Li,
``Magic Production and the Fundamental Forces of Nature,''
[arXiv:2611.29717 [hep-ph]].

\bibitem{Pham:2026cdt}
H.~Pham and M.~Spinrath,
``Regarding the Nature of Neutrinos and Quantum Magic,''
[arXiv:2612.14439 [hep-ph]].

\bibitem{Gargalionis:2026iki}
J.~Gargalionis, M.~J.~White, C.~D.~White and C.~D.~White,
``How special is magic in particle scattering?''
[arXiv:2612.18834 [hep-ph]].

\bibitem{Grabarczyk:2026otg}
R.~P.~Grabarczyk and C.~G.~Lester,
``Per-event quantum state tomography at particle colliders,''
[arXiv:2612.27204 [hep-ph]].

\bibitem{Maldacena:2002vr}
J.~M.~Maldacena,
``Non-Gaussian features of primordial fluctuations in single field inflationary models,''
JHEP \textbf{05}, 013 (2003)
[arXiv:astro-ph/0210603 [astro-ph]].

\bibitem{Maldacena:2011nz}
J.~M.~Maldacena and G.~L.~Pimentel,
``On graviton non-Gaussianities during inflation,''
JHEP \textbf{09}, 045 (2011)
[arXiv:1104.2846 [hep-th]].

\bibitem{Agrawal:2018gzp}
A.~Agrawal,
``Non-Gaussianity of Inflationary Gravitational Waves from the Field Equation,''
Int. J. Mod. Phys. D \textbf{28}, no.02, 1950036 (2018)
[arXiv:1804.01481 [astro-ph.CO]].

\bibitem{Baumann:2020dch}
D.~Baumann, C.~Duaso Pueyo, A.~Joyce, H.~Lee and G.~L.~Pimentel,
``The Cosmological Bootstrap: Spinning Correlators from Symmetries and Factorization,''
SciPost Phys. \textbf{11}, 071 (2021)
[arXiv:2005.04234 [hep-th]].

\bibitem{Gadde:2022cqi}
A.~Gadde, V.~Krishna and T.~Sharma,
``New multipartite entanglement measure and its holographic dual,''
Phys. Rev. D \textbf{106}, no.12, 126001 (2022)
[arXiv:2206.09723 [hep-th]].

\bibitem{Iizuka:2025caq}
N.~Iizuka, S.~Lin and M.~Nishida,
``More on genuine multientropy and holography,''
Phys. Rev. D \textbf{112}, no.6, 066014 (2025)
[arXiv:2504.16589 [hep-th]].

\bibitem{Bao:2018gck}
N.~Bao and I.~F.~Halpern,
``Conditional and Multipartite Entanglements of Purification and Holography,''
Phys. Rev. D \textbf{99}, no.4, 046010 (2019)
[arXiv:1805.00476 [hep-th]].

\bibitem{Umemoto:2018jpc}
K.~Umemoto and Y.~Zhou,
``Entanglement of Purification for Multipartite States and its Holographic Dual,''
JHEP \textbf{10}, 152 (2018)
[arXiv:1805.02625 [hep-th]].

\bibitem{Dwivedi:2019bzh}
S.~Dwivedi, V.~K.~Singh, P.~Ramadevi, Y.~Zhou and S.~Dhara,
``Entanglement on multiple $S^2$ boundaries in Chern-Simons theory,''
JHEP \textbf{08}, 034 (2019)
[arXiv:1906.11489 [hep-th]].

\bibitem{Bao:2019zqc}
N.~Bao and N.~Cheng,
``Multipartite Reflected Entropy,''
JHEP \textbf{10}, 102 (2019)
[arXiv:1909.03154 [hep-th]].

\bibitem{Cheng:2019aqf}
N.~Cheng,
``Optimized Correlation Measures in Holography,''
Phys. Rev. D \textbf{101}, no.6, 066009 (2020)
[arXiv:1909.09334 [hep-th]].

\bibitem{Chu:2019etd}
J.~Chu, R.~Qi and Y.~Zhou,
``Generalizations of Reflected Entropy and the Holographic Dual,''
JHEP \textbf{03}, 151 (2020)
[arXiv:1909.10456 [hep-th]].

\bibitem{Akers:2019gcv}
C.~Akers and P.~Rath,
``Entanglement Wedge Cross Sections Require Tripartite Entanglement,''
JHEP \textbf{04}, 208 (2020)
[arXiv:1911.07852 [hep-th]].

\bibitem{Dwivedi:2020jyx}
S.~Dwivedi, A.~Addazi, Y.~Zhou and P.~Sharma,
``Multi-boundary entanglement in Chern-Simons theory with finite gauge groups,''
JHEP \textbf{04}, 158 (2020)
[arXiv:2003.01404 [hep-th]].

\bibitem{Bhattacharya:2020ymw}
A.~Bhattacharya,
``Multipartite purification, multiboundary wormholes, and islands in $AdS_3/CFT_2$,''
Phys. Rev. D \textbf{102}, no.4, 046013 (2020)
[arXiv:2003.11870 [hep-th]].

\bibitem{Harper:2020wad}
J.~Harper,
``Multipartite entanglement and topology in holography,''
JHEP \textbf{03}, 116 (2021)
[arXiv:2006.02899 [hep-th]].

\bibitem{DeWolfe:2020vjp}
O.~DeWolfe, J.~Levin and G.~Smith,
``Multipartite optimized correlation measures and holography,''
Phys. Rev. D \textbf{102}, no.6, 066001 (2020)
[arXiv:2007.11587 [hep-th]].

\bibitem{Zou:2020bly}
Y.~Zou, K.~Siva, T.~Soejima, R.~S.~K.~Mong and M.~P.~Zaletel,
``Universal tripartite entanglement in one-dimensional many-body systems,''
Phys. Rev. Lett. \textbf{126}, no.12, 120501 (2021)
[arXiv:2011.11864 [quant-ph]].

\bibitem{Bao:2021vyq}
N.~Bao, A.~Chatwin-Davies and G.~N.~Remmen,
``Entanglement wedge cross section inequalities from replicated geometries,''
JHEP \textbf{07}, 113 (2021)
[arXiv:2106.02640 [hep-th]].

\bibitem{Gadde:2023zzj}
A.~Gadde, V.~Krishna and T.~Sharma,
``Towards a classification of holographic multi-partite entanglement measures,''
JHEP \textbf{08}, 202 (2023)
[arXiv:2304.06082 [hep-th]].

\bibitem{Yuan:2024yfg}
M.~K.~Yuan, M.~Li and Y.~Zhou,
``Reflected Multientropy and Its Holographic Dual,''
Phys. Rev. Lett. \textbf{135}, no.9, 091604 (2025)
[arXiv:2410.08546 [hep-th]].

\bibitem{Gadde:2024taa}
A.~Gadde, J.~Harper and V.~Krishna,
``Multi-invariants and bulk replica symmetry,''
JHEP \textbf{06}, 116 (2025)
[arXiv:2411.00935 [hep-th]].

\bibitem{Basak:2024uwc}
J.~K.~Basak, V.~Malvimat and J.~Yoon,
``A New Genuine Multipartite Entanglement Measure: from Qubits to Multiboundary Wormholes,''
PTEP \textbf{2026}, no.9, 093A02 (2026)
[arXiv:2411.11961 [hep-th]].

\bibitem{Iizuka:2024pzm}
N.~Iizuka, S.~Lin and M.~Nishida,
``Black hole multi-entropy curves --- secret entanglement between Hawking particles,''
JHEP \textbf{03}, 037 (2025)
[arXiv:2412.07549 [hep-th]].

\bibitem{Iizuka:2025ioc}
N.~Iizuka and M.~Nishida,
``Genuine multientropy and holography,''
Phys. Rev. D \textbf{112}, no.2, 026011 (2025)
[arXiv:2502.07995 [hep-th]].

\bibitem{Iizuka:2025elr}
N.~Iizuka, A.~Miyata and M.~Nishida,
``Multipartite Markov gaps and entanglement wedge multiway cuts,''
JHEP \textbf{10}, 148 (2025)
[arXiv:2507.15262 [hep-th]].

\bibitem{Bao:2025nbz}
N.~Bao, J.~Chu, Y.~Jiang and J.~March,
``Coarse-grained fixed-point tensor networks and holographic reflected entropy in 3D gravity,''
JHEP \textbf{02}, 107 (2026)
[arXiv:2509.10170 [hep-th]].

\bibitem{Yuan:2025dgx}
M.~K.~Yuan, M.~Li and Y.~Zhou,
``Multi-entropy from linking in Chern-Simons theory,''
JHEP \textbf{09}, 010 (2026)
[arXiv:2510.18408 [hep-th]].

\bibitem{Ju:2025eyn}
X.~X.~Ju, B.~H.~Liu, Y.~W.~Sun, B.~Y.~Xu and Y.~Zhao,
``Holographic multipartite entanglement structures in IR modified geometries,''
JHEP \textbf{03}, 095 (2026)
[arXiv:2512.20397 [hep-th]].

\bibitem{Ju:2025abf}
X.~X.~Ju, W.~B.~Pan, Y.~W.~Sun and Y.~Zhao,
``Entanglement wedge cross section triangle information and holographic entanglement of assistance,''
[arXiv:2512.21679 [hep-th]].

\bibitem{Basak:2026seh}
J.~K.~Basak, V.~Malvimat and J.~Yoon,
``$L$ Entropy: A New Genuine Multipartite Entanglement Measure,''
Phys. Rev. Lett. \textbf{136}, no.8, 080202 (2026)
[arXiv:2602.00617 [hep-th]].

\bibitem{Gadde:2026msg}
A.~Gadde,
``On genuine multipartite entanglement signals,''
[arXiv:2603.07680 [quant-ph]].

\bibitem{Ma:2026wpv}
C.~T.~Ma and M.~K.~Yuan,
``Separability from Multipartite Measures,''
[arXiv:2605.02097 [quant-ph]].

\bibitem{Ma:2026frw}
C.~T.~Ma,
``Covering Surfaces, Conical-Defect Continuation, and Multi-Entropy at Arbitrary Genus,''
[arXiv:2610.38208 [hep-th]].

\bibitem{Ma:2026wrv}
C.~T.~Ma,
``Negative Junction Logarithms in Scalar Multipartite Entanglement,''
[arXiv:2611.04220 [hep-th]].

\bibitem{Liu:2026qnj}
Y.~Liu, Y.~W.~Sun, R.~J.~Ying and J.~Y.~Zeng,
``Multipartite entanglement in holographic quenches: formation, saturation and history dependence,''
[arXiv:2612.45886 [hep-th]].

\bibitem{Shiraishi:2011st}
M.~Shiraishi, D.~Nitta and S.~Yokoyama,
``Parity Violation of Gravitons in the CMB Bispectrum,''
Prog. Theor. Phys. \textbf{126}, 937--959 (2011)
[arXiv:1108.0175 [astro-ph.CO]].

\bibitem{Cabass:2021fnw}
G.~Cabass, E.~Pajer, D.~Stefanyszyn and J.~Supe{\l},
``Bootstrapping large graviton non-Gaussianities,''
JHEP \textbf{05}, 077 (2022)
[arXiv:2109.10189 [hep-th]].

\bibitem{Dur:2000zz}
W.~D{\"u}r, G.~Vidal and J.~I.~Cirac,
``Three qubits can be entangled in two inequivalent ways,''
Phys. Rev. A \textbf{62}, 062314 (2000)
[arXiv:quant-ph/0005115 [quant-ph]].

\bibitem{Camanho:2014apa}
X.~O.~Camanho, J.~D.~Edelstein, J.~Maldacena and A.~Zhiboedov,
``Causality Constraints on Corrections to the Graviton Three-Point Coupling,''
JHEP \textbf{02}, 020 (2016)
[arXiv:1407.5597 [hep-th]].

\bibitem{Gottesman}
D.~Gottesman,
``Stabilizer Codes and Quantum Error Correction,''
Ph.D. thesis, California Institute of Technology (1997)
[arXiv:quant-ph/9705052].

\bibitem{Penington:2022dhr}
G.~Penington, M.~Walter and F.~Witteveen,
``Fun with replicas: tripartitions in tensor networks and gravity,''
JHEP \textbf{05}, 008 (2023)
[arXiv:2211.16045 [hep-th]].

\bibitem{Akella:2026}
S.~Akella and A.~Gadde,
``R{\'e}nyi multi-entropy of graph states and the $n\to 1$ limit,''
[arXiv:2610.27080 [quant-ph]].

\bibitem{Chakraborty:2023wdw}
T.~Chakraborty, J.~Chakravarty, V.~Godet, P.~Paul and S.~Raju,
``The Hilbert space of de Sitter quantum gravity,''
JHEP \textbf{01}, 132 (2024)
[arXiv:2303.16315 [hep-th]].

\end{thebibliography}
\end{document}